\documentclass{article}

\usepackage{color}

\usepackage{siunitx}
\usepackage{float}
\usepackage{standalone}
\usepackage{csquotes}
\usepackage{dsfont}
\usepackage{dsfont}
\usepackage{booktabs}
\usepackage{tabularx}
\usepackage{tikz}
\usetikzlibrary{arrows.meta}
\usepackage{dcolumn}

\usepackage{authblk}
\usepackage[round]{natbib}
\usepackage{amsmath}
\usepackage{amssymb}
\usepackage{mathtools}
\usepackage{bm}
\usepackage{doi}
\usepackage{hyperref}
\usepackage{url}
\usepackage[a4paper, margin=0.8in]{geometry}
\usepackage{cleveref}

\newcolumntype{d}[1]{D{.}{.}{#1}}

\crefname{section}{Sect.}{Sects.}
\Crefname{section}{Sect.}{Sects.}

\newcommand{\Ensm}{\overline{X}}
\newcommand{\ensm}{\overline{x}}

\newcommand{\Ensu}{\overline{U}}
\newcommand{\ensu}{\overline{u}}

\begin{document}

\title{Combining vine copulas and machine learning for postprocessing of temperature forecasts}

\author[1]{Ioannis Konstantinos Seisopoulos}
\author[1]{Ferdinand Buchner}
\author[2]{David Jobst}
\author[3]{Annette M\"{o}ller}
\author[1]{Claudia Czado}

\affil[1]{Technical University of Munich, Applied Mathematical Statistics, Boltzmannstra{\ss}e 3, 85748 Garching bei M\"{u}nchen, Germany}
\affil[2]{University of Hildesheim, Institute of Mathematics - IMMI, Samelsonplatz 1, 31141 Hildesheim, Germany}
\affil[3]{Bielefeld University, Faculty of Business Administration and Economics, Universit\"{a}tsstra{\ss}e 25, 33615 Bielefeld, Germany}

\maketitle

\begin{abstract}
To quantify the uncertainty in numerical weather prediction (NWP) forecasts, ensemble prediction systems are utilized in operational weather forecasting. Although ensembles of NWP forecasts continuously improve, they suffer from systematic bias and dispersion errors. To obtain well calibrated and sharp predictive probability distributions, statistical postprocessing methods are applied to NWP output. While earlier postprocessing methods relied on classical statistical regression models, more flexible machine learning based approaches such as distributional neural networks (DRNs) have emerged over the past years.
This work introduces a novel postprocessing approach that combines neural networks with the distributional flexibility of D-vine copulas. The new method is therefore called D-vine regression network (DVRN). We illustrate its performance for postprocessing of temperature by revisiting the EUPPBench comparison on a common data set. The DVRN approach is compared to three of the benchmark methods from the original benchmark and shows superior performance, especially for stations with higher altitude situated in more complex terrain.
\end{abstract}

\section{Introduction} \label{sec:introdution}

The state-of-the-art approach to weather forecasting utilizes numerical weather prediction (NWP) models \citep{Bauer&2015, Brotzge&2023}. These physics based models represent the dynamical physics of the atmosphere by a set of partial differential equations. The equations are discretized in space and time and evolved forward in time to predict future atmospheric states. The uncertainties inherent in the NWP model and the initial conditions as well as the resulting forecast uncertainties are addressed by ensemble prediction systems (EPS, \citealp{Bauer&2015}), consisting of multiple runs of the NWP model. For each run, variations in parameterizations or initial and boundary conditions are employed \citep{GneitingRaftery2005, Leutbecher2008}. To capture possible forecast biases and dispersion errors in the resulting ensemble forecasts \citep{HamillColucci1997}, statistical postprocessing has become a common approach to increase the reliability and quality of NWP ensemble forecasts within a probabilistic framework. The aim of statistical postprocessing is to improve calibration as well as forecast skill in the resulting probabilistic forecast \citep{GneitingRaftery2005, gneiting2014probabilistic}.

Many statistical postprocessing models are extensions and modifications of the ensemble model output statistics (EMOS, \citealp{gneiting2005calibrated}) and Bayesian model averaging (BMA, \citealp{raftery2005using}). Recent advances have led to the development of more flexible postprocessing methods that can incorporate complex nonlinear relationships between ensemble forecasts, additional predictors, and observations. A comparison of a selection of postprocessing methods is provided within the EUPPBench benchmark \citep{Demaeyer&2023}, evaluating these approaches on a common data set. In this study, three methods from the above benchmark will be revisited: autoregressive EMOS (AR-EMOS, \citealp{Moeller2016, Moeller2019}), distributional regression networks (DRN, \citealp{Rasp2018}) and D-vine quantile regression (DVQR, \citealp{kraus2017d}). DRN embeds EMOS in a neural network based framework, allowing the parameters of the forecast distribution to depend nonlinearly on the ensemble forecasts and also additional predictors. DVQR explicitly models the dependence between the ensemble forecast predictors using vine copulas \citep{czado2019} and gives flexible conditional distributions. For a short overview on vine copula-based probabilistic weather forecasting, we refer to \citet{Moeller2026}. AR-EMOS uses autoregressive processes to correct the ensemble forecasts and subsequently employs the AR-corrected ensemble in an EMOS approach.

We propose the D-vine regression network (DVRN), a new postprocessing method that combines the D-vine copula framework of DVQR with the neural network based parameter modeling based on initial results of \citet{Seisopoulos}. Instead of estimating fixed copula parameters as in conventional D-vine regression, we use neural networks to model copula parameters as functions of the available forecasts and additional predictors.
This allows the dependence structure among the variables to vary with previous ensemble forecasts as well as spatial and temporal predictors, while preserving the flexibility of the D-vine regression framework in modeling dependencies. Unlike the original DRN approach—which is restricted to a single parametric distribution (such as the Gaussian) to capture dependencies across variables, space, and time—the proposed method offers substantially greater flexibility for pairwise dependencies by combining neural networks with D-vine copulas. To evaluate the performance of the DVRN model, we build upon the EUPPBench benchmark \cite{Demaeyer&2023} and compare it against DRN, DVQR, and AR-EMOS.

Overall, DVRN shows superior predictive performance in terms of average scores across all test-set stations and time points. Stratifying the results by station altitude reveals that DVRN achieves the lowest CRPS \citep{Matheson1976} among all competitors for medium-altitude stations when averaged over time. Moreover, when averaged across both stations and time points within each altitude regime, DVRN outperforms all competing models in every regime except the lowest-altitude group.

The paper is structured as follows: \Cref{sec:data} presents the data used in the comparison, while \Cref{sec:methods} introduces the compared models, including our new method. In \Cref{sec:verification} evaluation metrics are defined on which the models are evaluated and compared in \Cref{sec:results}. Finally, \Cref{sec:outlook} concludes and provides a short outlook on future research directions.

\section{Data} \label{sec:data}

We use a subset of the EUPPBench dataset \citep{Demaeyer&2023} to estimate and compare the postprocessing methods described in \Cref{sec:methods}. It includes ensemble reforecasts and ensemble forecasts of 2\,m surface temperature produced by the Integrated Forecasting System (IFS) of European Centre for Medium-Range Weather Forecasts (ECMWF). Both, the reforecasts and forecasts, contain a control run (control member), as well as 10 and 50 perturbed forecast members, respectively. The reforecasts are produced twice a week on Monday and Thursday covering the 19 year period 1997--2016, which leads to $2087$ reforecast dates in total. The forecasts span the 2 year period 2017--2018, yielding $2 \times 365 = 730$ forecast dates in total. All ensemble (re)forecasts are initialized at 12 UTC, and we focus on a forecast lead time of 24 hours. As in the benchmark comparison of \cite{Demaeyer&2023}, we use the reforecasts as training data and the forecasts as test data.

The 2\,m surface temperature observations match the ensemble (re)forecasts of the original EUPPBench data at $229$ stations in Europe, covering mainly Belgium, France, Germany, Switzerland, Austria and the Netherlands. However, for our subsequent case study we evaluate the models on only $S=202$ stations, as AR-EMOS was not able to predict at all stations due to extensive blocks of missing values. We refer to \Cref{sec:results} for details on the subset of test data we utilized in our analysis.
For the ensemble reforecasts in the period 1997--2016, the reanalysis ERA5 \citep{Hersbach&2020} is used as ground truth for the stations, while for the ensemble forecasts in the period 2017-2018 real station-based observations are available.
In the subsequent analysis, we denote the ensemble mean and standard deviation of the $m$-member ensemble $x_{1,s,t},\ldots, x_{m,s,t}$ for the 2\,m surface temperature $y_{s,t}$ at station $s$ and time point $t$ as
\begin{align*}
 \overline{x}_{s,t}:=\frac{1}{m}\sum\limits_{i=1}^{m}x_{i,s,t}\quad \text{and}\quad  sd_{s,t}:=\sqrt{\frac{1}{m-1}\sum\limits_{i=1}^{m}(\overline{x}_{s,t}-x_{i,s,t})^2}.
\end{align*}
This refers to the ensemble of reforecasts in the training data, with $m_{\mathrm{train}}=11$, and to the ensemble forecasts with $m_{\mathrm{test}}=51$ in the test data, both including the control member. Corresponding to the realization $y_{s, t}$ we denote the random variable by $Y_{s, t}$. Similarly, we use $\overline{X}_{s,t}$ and $SD_{s,t}$ for random quantities with realizations $\overline{x}_{s,t}$ and $sd_{s,t}$, respectively. Additionally, spatial metadata, such as latitude, longitude, elevation, land use, model orography and as well as temporal metadata, such as the day of the year are available for all stations. \Cref{tab:overview variables} contains all available and used variables as well as metadata.

\begin{table}[ht]
  \centering
  \begin{tabularx}{\textwidth}{lX}
    \toprule
    Variable & Description \\
    \midrule
    $Y_{s,t}$ & 2 meter surface temperature at day $t$ and station $s$; random response \\
    $\Ensm_{s,t}$ & Random ensemble mean of 2 meter temperature forecast for day $t$ and station $s$\\
    $SD_{s,t}$ & Random  ensemble standard deviation of 2 meter temperature forecast for day $t$ and station $s$ \\
    \midrule
    \multicolumn{2}{c}{Meta variables} \\
    \midrule
    $doy_t$ & Day of the year for time point $t$ \\
    $woy_t$ & Week of the year for time point $t$ \\
    ($\mathrm{alt}^{\mathrm{model}}_s$) $\mathrm{alt}^{\mathrm{station}}_s$  & (Model-grid) altitude of station $s$ \\
    ($\mathrm{lat}^{\mathrm{model}}_s$) $\mathrm{lat}^{\mathrm{station}}_s$ & (Model-grid) latitude of station $s$ \\
    ($\mathrm{lon}^{\mathrm{model}}_s$) $\mathrm{lon}^{\mathrm{station}}_s$ & (Model-grid) longitude of station $s$ \\
    \bottomrule
  \end{tabularx}
  \caption{Overview of available variables and metadata.}
  \label{tab:overview variables}
\end{table}

\section{Postprocessing methods} \label{sec:methods}

We review the three postprocessing methods D-vine quantile regression, distributional regression network and autoregressive EMOS utilized in the EUPPBench benchmark comparison \citep{Demaeyer&2023} presented in \Cref{sec:results}. Furthermore, our novel postprocessing method combining vine copulas and neural networks is introduced and discussed in detail.

\subsection{D-vine quantile regression} \label{sec:DVQR}

D-vine quantile regression (DVQR) is a flexible, semiparametric regression approach based on vine copulas (see \citet{czado2022vine} for a short overview) that directly models the conditional distribution of a response variable given a set of predictors. It is based on D-vine copulas, a special class of vine copulas (see \citet{czado2019}, Sect. 4.2, for a detailed introduction to D-vine copulas). DVQR was introduced by \cite{kraus2017d} as a method for quantile regression that can capture complex, nonlinear, and non-Gaussian dependencies without specifying a parametric form for the conditional distribution.
The method relies on Sklar's Theorem \citep{sklar1959fonctions} and the decomposition of a multivariate copula into a sequence of bivariate copulas using conditioning. We illustrate this method in detail using our three-dimensional use-case.
Our goal is to model the conditional distribution function $F_{Y_{s, t} \mid \Ensm_{s, t}, SD_{s, t}} = F_{Y \mid \Ensm, SD}^{s, woy_t}$, which we estimate separately for each station $s$ and week of the year $woy_t$. For this we represent the corresponding joint distribution function and joint density as
\begin{align}
  F_{Y, \Ensm, SD}^{s, woy_t}(y_{s, t}, \ensm_{s, t}, sd_{s, t}) & = C^{s, woy_t}(F_{Y}^{s, woy_t}(y_{s, t}), F_{\Ensm}^{s, woy_t}(\ensm_{s, t}), F_{SD}^{s, woy_t}(sd_{s, t})), \nonumber \\
  f_{Y, \Ensm, SD}^{s, woy_t}(y_{s, t}, \ensm_{s, t}, sd_{s, t}) & = c^{s, woy_t}(F_{Y}^{s, woy_t}(y_{s, t}), F_{\Ensm}^{s, woy_t}(\ensm_{s, t}), F_{SD}^{s, woy_t}(sd_{s, t})) \label{eq:sklar density} \\
  & \cdot f_{Y}^{s, woy_t}(y_{s, t}) \cdot f_{\Ensm}^{s, woy_t}(\ensm_{s, t}) \cdot f_{SD}^{s, woy_t}(sd_{s, t}). \nonumber
\end{align}
Here, $C^{s, woy_t}$ is a copula with copula density $c^{s, woy_t}$, while $F_{Y}^{s, woy_t}$, $F_{\Ensm}^{s, woy_t}$, and $F_{S}^{s, woy_t}$ denote the marginal distribution functions, all for stations $s$ and the week of the year $woy_t$, with their corresponding densities denoted by lowercase $f$. We estimate the marginal distributions using kernel density estimation as implemented in \texttt{kde1d} by  \citet{kde1d}. It therefore remains to estimate the copula $C^{s, woy_t}$, for which we adopt a vine copula approach. Vine copulas construct higher-dimensional copulas from a sequence of bivariate copulas (pair-copulas). To simplify notation, we define three random variables on the copula scale in $[0, 1]$ as $V_{s, t} = F_{Y}^{s, woy_t}(Y_{s, t})$, $\Ensu_{s, t} = F_{\Ensm}^{s, woy_t}(\Ensm_{s, t})$, and $W_{s, t} = F_{SD}^{s, woy_t}(SD_{s, t})$. Their realizations are denoted by the respective lowercase letters. We can then decompose the density of the three-dimensional copula $C^{s, woy_t}$ as
\begin{equation} \label{eq:D-vine decomposition}
  c^{s, woy_t}(v_{s, t}, \ensu_{s, t}, w_{s, t}) = c_{V, \Ensu}^{s, woy_t}(v_{s, t}, \ensu_{s, t}) \cdot c_{\Ensu, W}^{s, woy_t}(\ensu_{s, t}, w_{s, t}) \cdot c_{V, W; \Ensu}^{s, woy_t}(h_{V \mid \Ensu}^{s, woy_t}(v_{s, t} \mid \ensu_{s, t}), h_{W \mid \Ensu}^{s, woy_t}(w_{s, t} \mid \ensu_{s, t}); \ensu_{s, t}).
\end{equation}
The pair-copula densities $c_{V, \Ensu}^{s, woy_t}$ and $c_{\Ensu, W}^{s, woy_t}$ describe the unconditional dependence between $V_{s, t}$ and $\Ensu_{s, t}$, and between $\Ensu_{s, t}$ and $W_{s, t}$, respectively. The pair-copula density $c_{V, W; \Ensu}^{s, woy_t}$ describes the dependence between $V_{s, t}$ and $W_{s, t}$ conditional on $\Ensu_{s, t}$. Its arguments are obtained from the unconditional pair-copulas through so-called h-functions:
\begin{equation*}
  h_{V \mid \Ensu}^{s, woy_t}(v_{s, t} \mid \ensu_{s, t}) = \frac{\partial C_{V, \Ensu}^{s, woy_t}(v_{s, t}, \ensu_{s, t})}{\partial \ensu_{s, t}}
  \quad \text{and} \quad
  h_{W \mid \Ensu}^{s, woy_t}(w_{s, t} \mid \ensu_{s, t}) = \frac{\partial C_{\Ensu, W}^{s, woy_t}(\ensu_{s, t}, w_{s, t})}{\partial \ensu_{s, t}}.
\end{equation*}
Furthermore, we adopt the simplifying assumption, which is common in vine copula literature. Under this assumption, the copula $C_{V, W; \Ensu}^{s, woy_t}$ does not directly depend on the conditioning value $\ensu_{s, t}$, i.e., $C_{V, W; \Ensu}^{s, woy_t}(\cdot, \cdot; \ensu_{s, t}) = C_{V, W; \Ensu}^{s, woy_t}(\cdot, \cdot)$. Substituting this construction into \eqref{eq:sklar density} yields the following model for the joint density:
\begin{align}
  f_{Y, \Ensm, SD}^{s, woy_t}(y_{s, t}, \ensm_{s, t}, sd_{s, t})
  = & c_{V, \Ensu}^{s, woy_t}(v_{s, t}, \ensu_{s, t}) \cdot c_{\Ensu, W}^{s, woy_t}(\ensu_{s, t}, w_{s, t}) \cdot c_{V, W; \Ensu}^{s, woy_t}(h_{V \mid \Ensu}^{s, woy_t}(v_{s, t} \mid \ensu_{s, t}), h_{W \mid \Ensu}^{s, woy_t}(w_{s, t} \mid \ensu_{s, t})) \label{eq:d vine density construction} \\
  \cdot & f_{Y}^{s, woy_t}(y_{s, t}) \cdot f_{\Ensm}^{s, woy_t}(\ensm_{s, t}) \cdot f_{SD}^{s, woy_t}(sd_{s, t}). \nonumber
\end{align}
As shown in \citet{kraus2017d}, this formulation allows us to readily obtain the conditional density $f_{Y \mid \Ensm, SD}^{s, woy_t}$ as
\begin{align}
  f_{Y \mid \Ensm, SD}^{s, woy_t}(y_{s, t} \mid \ensm_{s, t}, sd_{s, t})
  = & f_{Y}^{s, woy_t}(y_{s, t}) \cdot c_{V, \Ensu}^{s, woy_t}(F_{Y}^{s, woy_t}(y_{s, t}), F_{\Ensm}^{s, woy_t}(\ensm_{s, t})) \label{eq:DVQR model} \\
  \cdot & c_{V, W; \Ensu}^{s, woy_t}(h_{V \mid \Ensu}^{s, woy_t}(F_{Y}^{s, woy_t}(y_{s, t}) \mid F_{\Ensm}^{s, woy_t}(\ensm_{s, t})), h_{W \mid \Ensu}^{s, woy_t}(F_{SD}^{s, woy_t}(sd_{s, t}) \mid F_{\Ensm}^{s, woy_t}(\ensm_{s, t}))), \nonumber
\end{align}
and the corresponding conditional distribution function is given by
\begin{align}
  & F_{Y \mid \Ensm, SD}^{s, woy_t}(y_{s, t} \mid \ensm_{s, t}, sd_{s, t}) = \nonumber \\
  & h_{V \mid W; \Ensu}^{s, woy_t}\big(h_{V \mid \Ensu}^{s, woy_t}(F_{Y}^{s, woy_t}(y_{s, t}) \mid F_{\Ensm}^{s, woy_t}(\ensm_{s, t})) \mid h_{W \mid \Ensu}^{s, woy_t}(F_{SD}^{s, woy_t}(sd_{s, t}) \mid F_{\Ensm}^{s, woy_t}(\ensm_{s, t}))\big), \label{eq:DVQR conditional distribution}
\end{align}
where the outer most h-function is given by
\begin{equation*}
  h_{V \mid W; \Ensu}^{s, woy_t}(v_{s, t} \mid w_{s, t}) = \frac{\partial C_{V, W; \Ensu}^{s, woy_t}(v_{s, t}, w_{s, t})} {\partial w_{s, t}}.
\end{equation*}
Conditional quantiles at level $\alpha \in (0, 1)$ are then computed by inverting \eqref{eq:DVQR conditional distribution} as
\begin{equation*}
  q_{\alpha}^{s, woy_t}(\ensm_{s, t}, sd_{s, t}) = \left(F_{Y \mid \Ensm, SD}^{s, woy_t}\right)^{-1}(\alpha \mid \ensm_{s, t}, sd_{s, t}).
\end{equation*}

Typically, the pair-copulas in \eqref{eq:d vine density construction} are assumed to be parametric and are independently chosen from a set of possible copula families. For example, the pair-copula $C_{V, \Ensu}^{s, woy_t}(v_{s, t}, \ensu_{s, t}; \boldsymbol{\eta}_{V, \Ensu}^{s, woy_t})$ has a parameter (vector) $\boldsymbol{\eta}_{V, \Ensu}^{s, woy_t}$, which is estimated by maximizing the log-likelihood of the pair-copula evaluated on the training data $\mathcal{T}_{s, woy_t}$ for station $s$ and week of the year $woy_t$:
\begin{equation*}
  \sum_{t^\ast \in \mathcal{T}_{s, woy_t}} \ln c_{V, \Ensu}^{s, woy_t}(v_{s, t^\ast}, \ensu_{s, t^\ast}; \boldsymbol{\eta}_{V, \Ensu}^{s, woy_t}).
\end{equation*}
In our application, the training data $\mathcal{T}_{s, woy_t}$ used to estimate $\boldsymbol{\eta}_{V, \Ensu}^{s, woy_t}$ consist of all data points at station $s$ and days $t^\ast$ in the training period for which $\lvert woy_{t^\ast} - woy_t \rvert \leq 2$. The parameter $\boldsymbol{\eta}_{V, \Ensu}^{s, woy_{t^\ast}}$ is assumed to be constant and does not change across different pairs $(v_{s, t^\ast}, \ensu_{s, t^\ast})$. The copula family is selected from a given set of families as the one with the lowest copula AIC. This is implemented in the R library \texttt{vinereg} \citep{vinereg}. Estimating the other two pair-copulas $C_{\Ensu, W}^{s, woy_t}$ and $C_{V, W; \Ensu}^{s, woy_t}$ in the vine structure is done in a similar manner. Since there is one copula model together with three marginal models for each week of the year and each station, this results in a total of $(1 + 3) \times 52 \times 202 = 42,016$ models for the comparison data set.

In contrast to classical quantile regression, the entire conditional distribution is modeled jointly, which naturally avoids quantile crossings and automatically accounts for interactions and nonlinear effects among predictors. Furthermore, predictors are selected sequentially according to their contribution to the conditional log-likelihood, giving a predictor forward selection algorithm. Originally, D-vine regression was used to model financial risk with applications to stress testing. Since then, \cite{moller2018vine, jobst2025} and \cite{jobst2023d} have applied DVQR for statistical postprocessing of temperature and wind-speed ensemble forecasts, respectively.

\subsection{Distributional regression network} \label{sec:DRN}

\cite{Rasp2018} extended the classical EMOS approach by specifying the parameters of the predictive distribution through a shallow neural network. This approach later became popular under the name distributional regression network (DRN; \citealp{Schulz2021a}) and allows to account for non-linear covariate-effects in a data-driven way.
Our DRN implementation directly follows the one suggested by \cite{Demaeyer&2023} and uses their results. We assume a Gaussian distribution for the conditional distribution of $Y_{s,t}\vert \boldsymbol{X}_{s,t}=\boldsymbol{x}_{s,t}$, denoted by $\mathcal{N}(\mu(\boldsymbol{x}_{s,t}),\sigma^2(\boldsymbol{x}_{s,t}))$, with mean $\mu(\boldsymbol{x}_{s,t})$ and variance $\sigma^2(\boldsymbol{x}_{s,t})$ depending on 16 covariates $\boldsymbol{x}_{s,t}\in \mathbb{R}^{16}$. The specific choices of the utilized covariates are detailed below. The regression predictors $\boldsymbol{\vartheta}(\boldsymbol{x}_{s,t})=(\vartheta_\mu(\boldsymbol{x}_{s,t}), \vartheta_\sigma(\boldsymbol{x}_{s,t}))\in \mathbb{R}^2$ are specified via a neural network with one hidden layer consisting of 512 neurons and ReLU activation function. Consequently, the regression predictors are given as
\begin{align*}
    \boldsymbol{\vartheta}(\boldsymbol{x}_{s,t})=\boldsymbol{W}_2\cdot \mathrm{ReLU}(\boldsymbol{W}_1\cdot \boldsymbol{x}_{s,t}^T+\boldsymbol{b}_1)^T+\boldsymbol{b}_2,
\end{align*}
with weight matrices $\boldsymbol{W}_1\in \mathbb{R}^{512\times 16}$, $\boldsymbol{W}_2\in \mathbb{R}^{2\times 512}$ and bias terms $\boldsymbol{b}_1\in \mathbb{R}^{512}, \boldsymbol{b}_2\in \mathbb{R}^2$. In order to obtain the respective distribution parameters we specify the mean  and variance using the identity function and square function as inverse link functions, that is $\mu(\boldsymbol{x}_{s,t})=\vartheta_\mu(\boldsymbol{x}_{s,t})$ and $\sigma^2(\boldsymbol{x}_{s,t})=(\vartheta_\sigma(\boldsymbol{x}_{s,t}))^2$. The neural network employs as covariates $\boldsymbol{x}_{s,t}$ besides the empirical ensemble mean and standard deviation of surface temperature also spatio-temporal variables, see Table \ref{tab:overview variables} for an overview. All covariates besides the sine-transformed date and the embedding \citep{Guo2016}, are scaled to the interval $[0,1]$ using a min-max transformation. The embedding helps the model to become locally adaptive, since it maps each pair of station identifier and land-use to a six-dimensional  vector, which is updated during model training. As loss function for the DRN, we consider the CRPS (see, \Cref{sec:verification}). To account for the uncertainty in the parameter estimates arising from the optimization with Adam \citep{Kingma2014}, we repeat the model fitting ten times and average the estimated distribution parameters.
A restriction of the DRN approach is the assumption of a single parametric distribution, such as the Gaussian distribution. The method does not allow for explainable pair-wise different types of dependencies. Our novel method presented in the next section, relaxes this setting and thus allows to capture dependencies in a much more flexible way.

\subsection{D-vine regression network} \label{sec:DVRN}

We now introduce a new approach for postprocessing of the 2m surface temperature, which combines the ideas of DVQR in \Cref{sec:DVQR} and DRN in \Cref{sec:DRN} based on initial results from \cite{Seisopoulos}. While the DRN approach assumes a Gaussian distribution and simply estimates the parameters via a neural network, our new method combines the best of DVQR and DRN. It utilizes both, the data-driven flexibility of a neural network and the flexibility regarding dependence types introduced by using D-vine copulas as done in DVQR. Therefore we call this novel postprocessing model D-vine regression network (DVRN). The underlying model formulation is that of DVQR in \eqref{eq:DVQR model}, but with three main differences:
\vspace*{-0.2cm}
\begin{enumerate}
\setlength{\topsep}{0em}
\setlength{\parskip}{0em}
\setlength{\itemsep}{-0.1em}
  \item The marginal distributions are estimated parametrically and station-specific using the entire training data instead of a rolling training window.
  \item
  Pair-copulas are mixtures of several pair-copulas with different families. They are estimated once, pooling the data across all stations and the entire training period.
  \item Pair-copula parameters are estimated using a neural network adapting locally to stations and over different time points.
\end{enumerate}
The DVRN model formulation, with all parameters utilized in the following, is
\begin{align*}
  & f_{Y \mid \Ensm, SD}(y_{s, t} \mid \ensm_{s, t}, sd_{s, t}) \\
  = & f_{Y}^s(y_{s, t}; \mu_{Y_t}^s, \sigma_{Y_t}^s) \\
  & \cdot c_{V, \Ensu}(F_{Y}^s(y_{s, t}; \mu_{Y_t}^s, \sigma_{Y_t}^s), F_{\Ensm}^s(\ensm_{s, t}; \mu_{\Ensm_t}^s, \sigma_{\Ensm_t}^s); \boldsymbol{\omega}^{(V_{s, t}, \Ensu_{s, t})}(\mathbf{x}_{s, t}), \boldsymbol{\theta}^{(V_{s, t}, \Ensu_{s, t})}(\mathbf{x}_{s, t})) \\
  & \cdot c_{V, W; \Ensu}(h_{V \mid \Ensu}(F_{Y}^s(y_{s, t}; \mu_{Y_t}^s, \sigma_{Y_t}^s) \mid F_{\Ensm}^s(\ensm_{s, t}; \mu_{\Ensm_t}^s, \sigma_{\Ensm_t}^s); \boldsymbol{\omega}^{(V_{s, t}, \Ensu_{s, t})}(\mathbf{x}_{s, t}), \boldsymbol{\theta}^{(V_{s, t}, \Ensu_{s, t})}(\mathbf{x}_{s, t})), \\
  & \phantom{\cdot c_{V, W; \Ensu}(\;\,} h_{W \mid \Ensu}(F_{SD}^s(sd_{s, t}; \mu_{SD_t}^s, \sigma_{SD_t}^s) \mid F_{\Ensm}^s(\ensm_{s, t}; \mu_{\Ensm_t}^s, \sigma_{\Ensm_t}^s); \boldsymbol{\omega}^{(\Ensu_{s, t}, W_{s, t})}(\mathbf{x}_{s, t}), \boldsymbol{\theta}^{(\Ensu_{s, t}, W_{s, t})}(\mathbf{x}_{s, t})); \\
  & \phantom{\cdot c_{V, W; \Ensu}(\;\,} \boldsymbol{\omega}^{(V_{s, t}, W_{s, t}; \Ensu_{s, t})}(\mathbf{x}_{s, t}), \boldsymbol{\theta}^{(V_{s, t}, W_{s, t}; \Ensu_{s, t})}(\mathbf{x}_{s, t})).
\end{align*}
Here, the pair-copulas do not have superscripts, since they are estimated jointly over stations and all time points. The marginal distributions retain the station specific superscript, as explained below.

\subsubsection{Marginal distributions}
For the marginal distributions, we make the distributional assumptions
\begin{equation} \label{eq:DVRN margin formulation}
  Y_{s, t} \sim \mathcal{N}\!\left(\mu_{Y_t}^s, {\sigma_{Y_t}^s}^{2}\right),
  \Ensm_{s, t} \sim \mathcal{N}\!\left(\mu_{\Ensm_t}^s, {\sigma_{\Ensm_t}^s}^{2}\right), \text{ and }
  \ln SD_{s, t} \sim \mathcal{N}\!\left(\mu_{SD_t}^s, {\sigma_{SD_t}^s}^{2}\right).
\end{equation}
The parameters of the normal distributions in \eqref{eq:DVRN margin formulation} are estimated using ordinary least squares and the covariate vector
\begin{equation*}
  \mathbf{r}_t = \left(1,
  \sin\!\left(\frac{2\pi doy_t}{365.25}\right),
  \cos\!\left(\frac{2\pi doy_t}{365.25}\right),
  \sin\!\left(\frac{4\pi doy_t}{365.25}\right),
  \cos\!\left(\frac{4\pi doy_t}{365.25}\right)
  \right)^{\top}.
\end{equation*}

For each variable $\mathrm{var}_{s, t} \in \{Y_{s, t}, \Ensm_{s, t},\ln  SD_{s, t}\}$ the marginal mean is estimated with the linear predictor $\hat{\mu}_{\mathrm{var}_t}^s = \mathbf{r}_t^\top \widehat{\boldsymbol{\beta}}_\mathrm{var}^s$
with parameter estimates
$\widehat{\boldsymbol{\beta}} _\mathrm{var}^s$. Then, we use the residuals $e_{\mathrm{var},s,t} = \mathrm{var}_{s,t} - \hat{\mu}_{\mathrm{var}_t}^{s}$ to determine the regression parameter estimates for the residuals denoted by $\widehat{\boldsymbol{\alpha}}_\mathrm{var}^s$ by an ordinary least-squares regression of $\ln(e_{\mathrm{var},s,t}^{2}+10^{-6})$ on $\mathbf{r}_t$. The fitted seasonal standard deviation is then
\(
  \ln\widehat{\sigma}_{\mathrm{var}_t}^{s}
  =
  \frac{1}{2}
  \left(
    \mathbf{r}_t^\top\widehat{\boldsymbol{\alpha}}_\mathrm{var}^s
    -c_{\chi}
  \right),
  c_{\chi}=\psi(1/2)+\ln 2.
\)
Here, $\psi$ denotes the digamma function. The correction follows
from $E[\ln Z^2]=c_{\chi}$ for $Z\sim\mathcal{N}(0,1)$
\citep[Sect.~2]{Harvey1976}, while $10^{-6}$ prevents taking
the logarithm of zero.
The fitted marginal distributions are used to transform the random variables to the copula scale as
\begin{equation*}
  V_{s, t} = \Phi\!\left(\frac{Y_{s, t} - \widehat{\mu}_{Y_t}^s}{\widehat{\sigma}_{Y_t}^s}\right),
  \Ensu_{s, t} = \Phi\!\left(\frac{\Ensm_{s, t} - \widehat{\mu}_{\Ensm_t}^s}{\widehat{\sigma}_{\Ensm_t}^s}\right), \text{ and }
  W_{s, t} = \Phi\!\left(\frac{\ln SD_{s, t} - \widehat{\mu}_{SD_t}^s}{\widehat{\sigma}_{SD_t}^s}\right).
\end{equation*}

\subsubsection{Mixture pair-copulas}

Each pair-copula between two variables $e \in \mathcal{E} = \{(V_{s, t}, \Ensu_{s, t}), (\Ensu_{s, t}, W_{s, t}), (V_{s, t}, W_{s, t}; \Ensu_{s, t})\}$ is a weighted three-component copula mixture consisting of a Gaussian pair-copula component and two sign-adaptive Clayton \citep{Clayton1978} pair-copula components with rotation pairs $(0^\circ, 90^\circ)$ and $(180^\circ, 270^\circ)$ \citep[Sect.~3.6]{czado2019}. For a variable pair $e \in \mathcal{E}$, the mixture pair-copula density is given by
\begin{equation} \label{eq:mixture pair copula density}
  c_e^{\mathrm{mix}}\left(u, v; \boldsymbol{\omega}^e(\mathbf{x}_{s, t}), \boldsymbol{\theta}^e(\mathbf{x}_{s, t})\right)
  = \sum_{k = 1}^{3} \omega_k^e (\mathbf{x}_{s, t}) c_k^e \left(u, v; \theta_k^e (\mathbf{x}_{s, t})\right)
\end{equation}
and has a non-negative vector of weights $\boldsymbol{\omega}^e(\mathbf{x}_{s,t}) = (\omega_G^e(\mathbf{x}_{s,t}), \omega_{0/90}^e(\mathbf{x}_{s,t}), \omega_{180/270}^e(\mathbf{x}_{s,t}))^\top$, which sum to one, and a vector of copula parameters $\boldsymbol{\theta}^e(\mathbf{x}_{s,t})$. The parameters of the mixture component pair copulas and the mixture weights can depend on a time and station varying covariate vector $\mathbf{x}_{s,t}$ specified in Table \ref{tab:dvrn_predictors}, which in contrast to DVQR of \Cref{sec:DVQR} allows for a time and station varying dependence model.

\begin{table}[ht]
  \centering
  \begin{tabular}{rll}
    \toprule
    No. & Predictor & Description \\
    \midrule
        1 & $doy_t$ & Day of the year at valid time \\
        2 & $\ensm^{\mathrm{last}}_{s,t}$ & Ensemble mean of the latest eligible forecast \\
        3 & $sd^{\mathrm{last}}_{s,t}$ & Ensemble standard deviation of the latest eligible forecast \\
      4-5 & $\ensm^{[L]}_{s,t}$ & Ensemble mean from the $L$-day lookback, $L \in \{7, 14\}$ \\
      6-7 & $\Delta_L\ensm_{s,t}$ & Latest ensemble mean minus the $L$-day lookback mean, $L \in \{7, 14\}$ \\
      8-9 & $sd^{[L]}_{s,t}$ & Ensemble standard deviation from the $L$-day lookback, $L \in \{7, 14\}$ \\
    10-11 & $\Delta_L sd_{s,t}$ & Latest ensemble spread minus the $L$-day lookback spread, $L \in \{7, 14\}$ \\
    12-13 & $I^{\mathrm{temp}}_{L,s,t}$ & Availability indicator for the $L$-day lookback, $L \in \{7, 14\}$ \\
    14-15 & ($\mathrm{alt}^{\mathrm{model}}_s$) $\mathrm{alt}^{\mathrm{station}}_s$ & (Model-grid) altitude of station $s$ \\
    16-17 & ($\mathrm{lat}^{\mathrm{model}}_s$) $\mathrm{lat}^{\mathrm{station}}_s$ & (Model-grid) latitude of station $s$ \\
    18-19 & ($\mathrm{lon}^{\mathrm{model}}_s$) $\mathrm{lon}^{\mathrm{station}}_s$ & (Model-grid) longitude of station $s$ \\
       20 & $\varepsilon^{\mathrm{last}}_{s,t}$ & Most recent eligible forecast error \\
    21-22 & $\bar{\varepsilon}^{(L)}_{s,t}$ & Mean of up to $L \in \{7, 30\}$ most recent eligible forecast errors \\
       23 & $\overline{|\varepsilon|}^{(7)}_{s,t}$ & Mean absolute error of up to 7 most recent eligible cases \\
       24 & $I^{\mathrm{err}}_{s,t}$ & Availability indicator for verified forecast errors \\
    \bottomrule
  \end{tabular}
  \caption{Non-embedding predictors used by DVRN.}
  \label{tab:dvrn_predictors}
\end{table}

For each variable pair $e \in \mathcal{E}$, we utilize two separate heads of the neural network, one for the copula parameter vector and one for the mixture-weight vector. The neural network for the copula parameter vector consists of two hidden layers with 128 nodes each. Both hidden layers are followed by a layer normalization \citep{Ba2016}, a GELU activation \citep{hendrycks2016gaussian}, and a dropout with rate $0.1$ \citep{Srivastava2014}. The output of this neural network head is an unconstrained scalar $z^e_{s,t}\in\mathbb{R}$, which needs to be transformed to valid family specific copula parameters. This is done first by transforming it to a Kendall's $\tau \in [0, 1]$ using $\tau^e_{s,t} = \tanh z^e_{s,t}(\mathbf{x}_{s, t})$, and second by using a one-to-one correspondence between Kendall's $\tau$ and a copula parameter \citep[Sect.~3.5]{czado2019}. For the Gaussian component this is $\theta_1^e(\mathbf{x}_{s, t}) = \sin\left(\frac{\pi}{2}\tau^e_{s,t}(\mathbf{x}_{s, t}\right))$, and for the two Clayton components ($k = 2, 3$) it is $\theta_k^e(\mathbf{x}_{s, t}) = \frac{2\lvert\tau^e_{s,t}(\mathbf{x}_{s, t})\rvert}{1 - \lvert\tau^e_{s,t}(\mathbf{x}_{s, t})\rvert}$. The sign of $\tau^e_{s,t}(\mathbf{x}_{s, t})$ determines the specific rotation of the Clayton pair-copula. This is $0^\circ$ ($180^\circ$) for a non-negative sign and $90^\circ$ ($270^\circ$) for a negative sign for $k = 2$ ($k = 3$), respectively.

Following the mixture-of-experts principle \citep{Jacobs1991,Jordan1994}, the separate neural mixture-weight head consists of one hidden layer with 64 nodes, GELU activation functions, and produces three unrestricted logits $\mathbf{g}^e(\mathbf{x}_{s, t}) = (g_1^e(\mathbf{x}_{s, t}), g_2^e(\mathbf{x}_{s, t}), g_3^e(\mathbf{x}_{s, t}))^\top \in \mathbb{R}^3.$ These are transformed into mixture weights using a scaled softmax, which enforces non-negative weights that sum to one, given by $\omega_k^e(\mathbf{x}_{s, t}) = \exp\!\{2 g_k^e(\mathbf{x}_{s, t})\} / \displaystyle \sum_{j = 1}^{3}\exp\!\{2g_j^e(\mathbf{x}_{s, t})\}, \, k = 1, 2, 3$.

\subsubsection{Neural network inputs}

Let $a_{s,t}$ denote the initialization time of the forecast at station
$s$ with valid time $t$. A historical forecast is eligible if its
initialization time is strictly earlier than $a_{s,t}$, its valid time
is strictly earlier than $t$, and its ensemble mean and standard
deviation are available.
Write $\ensm^{\mathrm{last}}_{s,t}$ and $sd^{\mathrm{last}}_{s,t}$ for the
mean and standard deviation of the most recently issued eligible
forecast. For $L\in\{7,14\}$, let $\ensm^{[L]}_{s,t}$ and $sd^{[L]}_{s,t}$
denote the corresponding summaries of the most recently issued eligible
forecast initialized at or before $a_{s,t}-L\,\mathrm{days}$. The
tendencies compare these two historical states $\Delta_L\ensm_{s,t} = \ensm^{\mathrm{last}}_{s,t}-\ensm^{[L]}_{s,t}, \Delta_L sd_{s,t} = sd^{\mathrm{last}}_{s,t}-sd^{[L]}_{s,t}$.
If the $L$-day lookup is unavailable, we use the latest eligible
summaries for that lookup, set both tendencies to zero, and set its
availability indicator $I^{\mathrm{temp}}_{L,s,t}$ to zero.
For historical forecast errors, we use
$\varepsilon^{\mathrm{ens}}_{s,\ell}
  = y_{s,\ell}-\ensm_{s,\ell}$
only when the verifying time $\ell$ is strictly earlier than
$a_{s,t}$. The error features are the latest eligible error, the
mean of up to seven and up to thirty eligible errors, and the mean
absolute error of up to seven eligible errors. In each case we use the
most recent eligible cases. When the error history is empty, all four
summaries and the indicator $I^{\mathrm{err}}_{s,t}$ are set to zero.

\subsubsection{Illustrative training and test cases}
To clarify the above input variables, we consider the training forecast at Humain initialized on 8 January 2016 ($a_{s,t}$), valid on 9 January ($t$).
Its latest eligible forecast was initialized on 5 January
and valid on 6 January, so its initialization is three days old.
The 7- and 14-day lookups select forecasts initialized on
1 January 2016 and 25 December 2015, respectively
(\Cref{fig:dvrn_history_training_gap}(a)).
Considering the test forecast initialized on
1 February 2017, valid on 2 February, it uses the latest forecast
initialized on 31 January and valid on 1 February.
Its 7- and 14-day lookups select 25 and 18 January,
respectively (\Cref{fig:dvrn_history_test}(b)). The difference
concerns the age of the available history.
Under this regime, the latest eligible errors verify on 6 January in the training example and 31 January in the test example.
\Cref{tab:dvrn_predictors} lists the 24 non-embedding predictors.
They are standardized using the observed training data. Missing historical forecast
summaries are set to zero. Let
$\mathbf{x}^{\mathrm{pred}}_{s,t}\in\mathbb{R}^{24}$ denote the resulting
vector. For pair $e$, we append a learned station embedding
$\boldsymbol{\xi}^{e}_s\in\mathbb{R}^{12}$ to obtain a
36-dimensional input for both heads of that pair.

\begingroup
\providecommand{\ensm}{\overline{x}}
\definecolor{DvrnLookback}{HTML}{24577A}
\definecolor{DvrnLatest}{HTML}{236A52}
\definecolor{DvrnCurrent}{HTML}{A46313}
\definecolor{DvrnGuide}{HTML}{777777}
\newcommand{\dvrnHistoryRow}[3]{%
  \node[history case] (#1) {#2\\[1pt]#3};%
}
\newcommand{\dvrnHistoryPair}[3]{%
  $\bigl(\ensm^{#1}_{s,t},\,sd^{#1}_{s,t}\bigr)=(#2,\,#3)$%
}

\newcommand{\dvrnHistoryInterval}[5]{%
  \coordinate (interval-top) at ([xshift=#3]#1);
  \coordinate (interval-bottom) at ([xshift=#3]#2);
  \draw[#5,line width=0.65pt]
    ([xshift=-1.4mm]interval-top) -- ([xshift=1.4mm]interval-top)
    (interval-top) --
      node[midway,anchor=south,rotate=90,inner sep=2pt,
           font=\footnotesize,text=#5] {#4}
    (interval-bottom)
    ([xshift=-1.4mm]interval-bottom) -- ([xshift=1.4mm]interval-bottom);
}
\begin{figure*}[ht]
  \centering
  \resizebox{0.98\textwidth}{!}{%
    \linespread{1}\selectfont
    \begin{tikzpicture}[
      font=\small,
      history text/.style={anchor=north west,align=left,
                           inner sep=0pt,outer sep=0pt},
      history rule/.style={history text,text width=3.65cm},
      history case/.style={history text,text width=4.65cm}
    ]
      \matrix (history) [
        ampersand replacement=\&,
        row sep=3mm,column sep=16mm,inner sep=0pt,outer sep=0pt
      ] {
        \node[history rule,font=\small\bfseries] (timing-title)
          {Forecast timing};
        \&
        \node[history case,font=\large\bfseries] {(a) Training example};
        \&
        \node[history case,font=\large\bfseries] {(b) Test example};
        \\

        \node[history rule] (rule-14)
          {\textbf{14-day cutoff}\\[1pt]$a_{s,t}-14\,\mathrm{days}$};
        \&
        \dvrnHistoryRow{train-14}{25 Dec 2015}
          {Valid 26 Dec 2015.\\[2pt]
           \dvrnHistoryPair{[14]}{283.415}{0.386}}
        \&
        \dvrnHistoryRow{test-14}{18 Jan 2017}
          {Valid 19 Jan 2017.\\[2pt]
           \dvrnHistoryPair{[14]}{264.474}{0.615}}
        \\

        \node[history rule] (rule-7)
          {\textbf{7-day cutoff}\\[1pt]$a_{s,t}-7\,\mathrm{days}$};
        \&
        \dvrnHistoryRow{train-7}{1 Jan 2016}
          {Valid 2 Jan 2016.\\[2pt]
           \dvrnHistoryPair{[7]}{277.513}{0.281}}
        \&
        \dvrnHistoryRow{test-7}{25 Jan 2017}
          {Valid 26 Jan 2017.\\[2pt]
           \dvrnHistoryPair{[7]}{266.624}{1.042}}
        \\

        \node[history rule] {\textbf{Latest eligible forecast}};
        \&
        \dvrnHistoryRow{train-last}{5 Jan 2016}
          {Valid 6 Jan 2016 ($a_{s,t}-2\,\mathrm{days}$).\\[2pt]
           \dvrnHistoryPair{\mathrm{last}}{277.763}{0.323}}
        \&
        \dvrnHistoryRow{test-last}{31 Jan 2017}
          {Valid 1 Feb 2017 ($a_{s,t}$).\\[2pt]
           \dvrnHistoryPair{\mathrm{last}}{272.920}{1.402}}
        \\

        \node[history rule] (rule-init)
          {\textbf{Current initialization}\\[1pt]$a_{s,t}$};
        \&
        \node[history case,text=DvrnCurrent] (train-init) {8 Jan 2016};
        \&
        \node[history case,text=DvrnCurrent] (test-init) {1 Feb 2017};
        \\
        \node[history rule]
          {\textbf{Current valid time}\\[1pt]$t=a_{s,t}+24\,\mathrm{h}$};
        \&
        \node[history case] (train-valid) {9 Jan 2016};
        \&
        \node[history case] (test-valid) {2 Feb 2017};
        \\
      };

      \node[history text,text=black!65,font=\footnotesize]
        at ([yshift=4.5mm]timing-title.north west)
        {Station Humain, Belgium. In each historical row, the first date is the forecast initialization.
         Vertical spacing is schematic.};

      \foreach \panel in {train,test} {
        \foreach \stage in {14,7,last,init,valid} {
          \coordinate (\panel-\stage-dot)
            at ([xshift=-3mm,yshift=-1.5mm]\panel-\stage.north west);
        }
        \draw[-{Stealth[length=2.4mm]},DvrnGuide,line width=0.8pt]
          ([yshift=2mm]\panel-14-dot) --
          ([yshift=-4.5mm]\panel-valid-dot);
        \fill[DvrnLookback] (\panel-14-dot) circle[radius=2.6pt];
        \fill[DvrnLookback] (\panel-7-dot) circle[radius=2.6pt];
        \fill[DvrnLatest] (\panel-last-dot) circle[radius=2.6pt];
        \fill[DvrnCurrent] (\panel-init-dot) circle[radius=2.6pt];
        \fill[black!85] (\panel-valid-dot) circle[radius=2.6pt];
      }

      \foreach \stage in {14,7,init} {
        \coordinate (rule-\stage-level)
          at ([yshift=-1.5mm]rule-\stage.north west);
      }
      \dvrnHistoryInterval{rule-14-level}{rule-init-level}{-15mm}
        {14 calendar days}{DvrnGuide}
      \dvrnHistoryInterval{rule-7-level}{rule-init-level}{-8mm}
        {7 calendar days}{DvrnGuide}
      \dvrnHistoryInterval{train-last-dot}{train-init-dot}{-7mm}
        {3 days}{DvrnLatest}
      \dvrnHistoryInterval{test-last-dot}{test-init-dot}{-7mm}
        {1 day}{DvrnLatest}

      \draw[black!22,line width=0.5pt]
        ([yshift=-1.5mm]history.south west) --
        ([yshift=-1.5mm]history.south east);
      \node[history text,font=\footnotesize]
        at ([yshift=-3mm]history.south west) {%
          Mean--SD pairs are historical inputs in kelvins.
          Both lookups are available, so
          $I^{\mathrm{temp}}_{7,s,t}=I^{\mathrm{temp}}_{14,s,t}=1$.\\[2pt]
          At current valid time $t$ we predict the observed temperature $y_{s,t}$.
          Errors require verification before $a_{s,t}$.%
        };
    \end{tikzpicture}%
  }
  \caption{Training and test forecast histories at station Humain, Belgium.}
  \label{fig:dvrn_history_examples}
  \label{fig:dvrn_history_training_gap}
  \label{fig:dvrn_history_test}
\end{figure*}
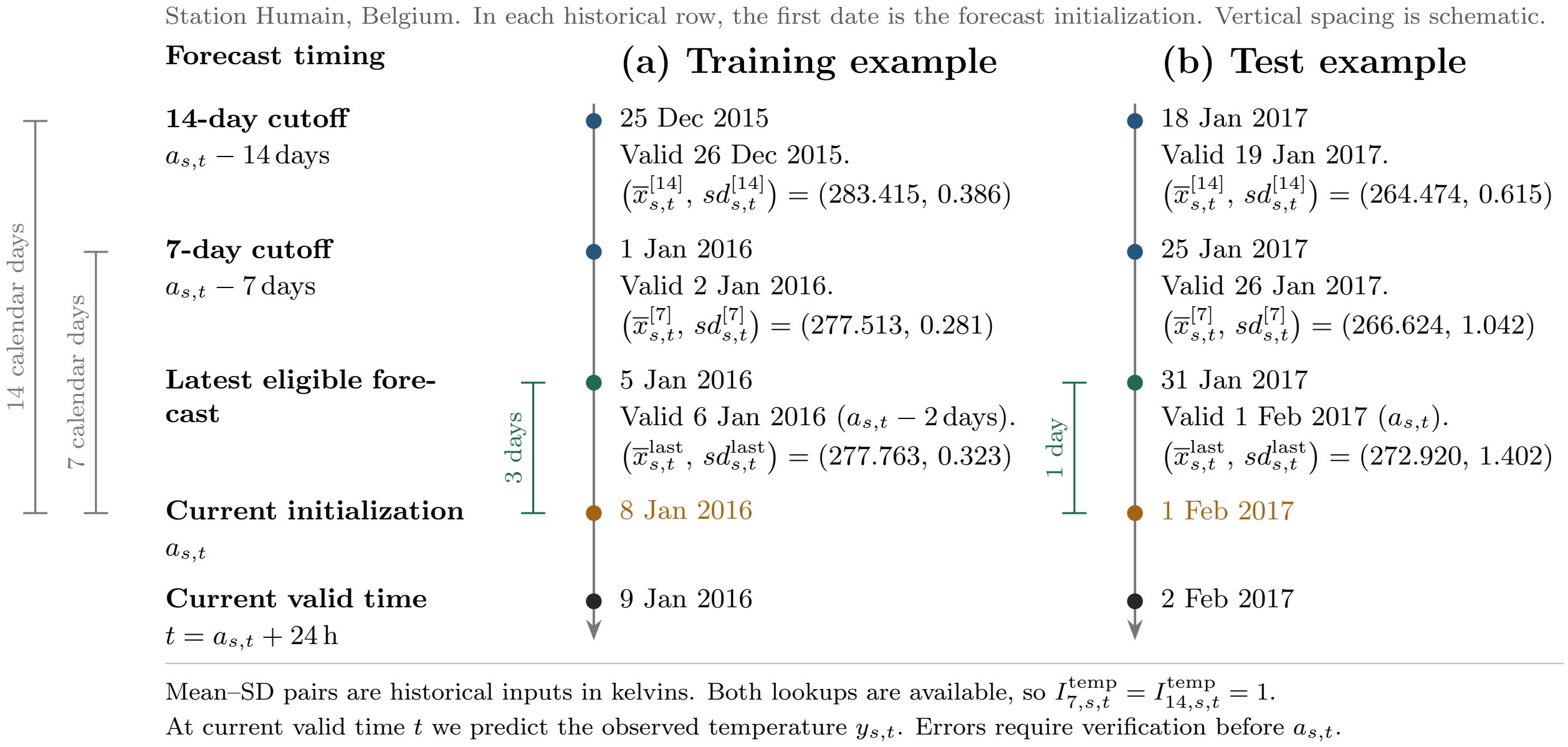
\endgroup

\subsubsection{Estimation and predictive distribution}

The individual mixture pair-copulas are estimated sequentially by maximizing the individual pair-copula log-likelihood corresponding to
\eqref{eq:mixture pair copula density}. We first fit the variable pairs $(V_{s, t}, \Ensu_{s, t})$ and $(\Ensu_{s, t}, W_{s, t})$, followed by the pair $(V_{s, t}, W_{s, t}; \Ensu_{s, t})$ using the conditional pseudo-observations obtained from the respective $h$-functions. Each variable pair has separate neural networks, with parameters estimated jointly over all stations and time points. The conditional distribution is evaluated through the composition of $h$-functions described in \Cref{sec:DVQR}.
Subsequently, all three pair-copula models are fine-tuned jointly with a conditional location--scale calibration network. Writing $\widehat{\mu}_{Y_t}^{s}$ for the fitted observation marginal mean of $Y_{s,t}$ in \eqref{eq:DVRN margin formulation}, calibration transforms the raw conditional predictive variable as
\begin{equation}
  Y^{\mathrm{cal}}_{s,t}
  =\widehat{\mu}_{Y_t}^{s}+\delta_{s,t}
   +\kappa_{s,t}\bigl(Y^{\mathrm{raw}}_{s,t}-\widehat{\mu}_{Y_t}^{s}\bigr),
  \kappa_{s,t}>0.
  \label{eq:dvrn_calibration}
\end{equation}
The calibration network uses the 24 non-embedding predictors, a separate eight-dimensional station embedding, and one hidden layer with 32 GELU units. The output layer is initialized with $\delta_{s, t} = 0$, $\kappa_{s, t} = 1$. Let $F^{\mathrm{cal}}_{s,t}$ denote the calibrated conditional  distribution function of $Y_{s,t}^{\mathrm{cal}}$ given the covariates and embeddings.
The CRPS (see \Cref{sec:scoringrules}) of the  predictive distribution $Y^{\mathrm{cal}} $ is denoted as $\mathrm{CRPS}(F^{\mathrm{cal}}_{s,t},y_{s,t})$.
During joint fine-tuning, $\mathrm{CRPS}(F^{\mathrm{cal}}_{s,t},y_{s,t})$ is evaluated numerically
using the trapezoidal rule on 51 quantiles $  z_{j,s,t}=\widehat{\mu}_{Y_t}^{s}+\widehat{\sigma}_{Y_t}^{s}\Phi^{-1}(p_j), p_j=0.005+0.99\frac{j-1}{50}, j=1,\ldots,51$.
Here, $\widehat{\sigma}_{Y_t}^{s}$ is the fitted observation marginal standard deviation of $Y_{s,t}$ in
\eqref{eq:DVRN margin formulation}. The marginal
parameters are held fixed during fine-tuning. Evaluating the
calibrated conditional distribution function at these grid points and integrating
the squared differences from the observation indicator gives
the numerical score $\mathcal{C}_{51,s,t} = \sum_{j=1}^{50} \frac{z_{j+1,s,t}-z_{j,s,t}}{2} \left(\ell_{j,s,t}+\ell_{j+1,s,t}\right)$, where $\ell_{j,s,t} =  \left[F^{\mathrm{cal}}_{s,t}(z_{j,s,t}) - \mathds{1}\{y_{s,t}\leq z_{j,s,t}\} \right]^2$.
The grid remains fixed during fine-tuning, while gradients
propagate through the calibrated conditional distribution function evaluations
to the pair copula and calibration networks.
For training cases $\mathcal{T}$, the joint objective is $\mathcal{L}_{\mathrm{joint}} = \frac{1}{|\mathcal{T}|} \sum_{(s,t)\in\mathcal{T}}\mathcal{C}_{51,s,t}+0.05\,\mathcal{L}_{\mathrm{NLL}}$.
Here, $\mathcal{L}_{\mathrm{NLL}}$ is the mean negative log-likelihood
of the joint copula density,
\begin{equation*}
  \begin{aligned}
    \mathcal{L}_{\mathrm{NLL}}
    = \frac{-1}{|\mathcal{T}|}
      \sum_{(s,t)\in\mathcal{T}}&\Bigl[
    \ln c_{V,\Ensu}\bigl(
      v_{s,t},\ensu_{s,t};
      \boldsymbol{\omega}^{(V_{s,t},\Ensu_{s,t})}(\mathbf{x}_{s,t}),
      \boldsymbol{\theta}^{(V_{s,t},\Ensu_{s,t})}(\mathbf{x}_{s,t})
    \bigr) \\
    &+\ln c_{\Ensu,W}\bigl(
      \ensu_{s,t},w_{s,t};
      \boldsymbol{\omega}^{(\Ensu_{s,t},W_{s,t})}(\mathbf{x}_{s,t}),
      \boldsymbol{\theta}^{(\Ensu_{s,t},W_{s,t})}(\mathbf{x}_{s,t})
    \bigr) \\
    &+\ln c_{V,W;\Ensu}\bigl(
      h_{V\mid\Ensu}(v_{s,t}\mid\ensu_{s,t}),
      h_{W\mid\Ensu}(w_{s,t}\mid\ensu_{s,t});
      \boldsymbol{\omega}^{(V_{s,t},W_{s,t};\Ensu_{s,t})}(\mathbf{x}_{s,t}),
      \boldsymbol{\theta}^{(V_{s,t},W_{s,t};\Ensu_{s,t})}(\mathbf{x}_{s,t})
    \bigr)\Bigr].
  \end{aligned}
\end{equation*}
For testing purposes, we create conditional quantiles $q_{j,s,t}=(F^{\mathrm{cal}}_{s,t})^{-1}(j/52)$,
$j=1,\ldots,51$. These are obtained by numerically inverting the two conditional $h$-functions in sequence. This recursive construction follows the conditional-distribution calculation underlying D-vine regression discussed in \Cref{sec:DVQR}. Then we apply the calibration in \eqref{eq:dvrn_calibration}.

\subsection{Autoregressive EMOS}
\label{sec:AR-EMOS}

To account for dependencies among subsequent time points in temperature observations and forecasts, an autoregressive version of EMOS (AR-EMOS) was proposed by \cite{Moeller2016} and further refined in \cite{Moeller2019, Jobst2024}.
To correct the ensemble forecasts at a station $s$ for underlying autoregressive behavior, an AR process is fitted to the forecast error of each ensemble forecast $x_{1,s,t},\ldots,x_{m,s,t}$ at station $s$ individually.
Since the number of ensemble members differs in the EUPPBench training and test data, a necessary modification utilized for the model setup in  \cite{Demaeyer&2023} was to fit the AR-process not to each forecast error series individually, but to the error series of the control forecast and the error series of the mean of the remaining members. This way, the fit could be directly carried over to the evaluation on the test data despite the different number of members in the two data sets.

Let the forecast error, i.e. the difference between the observation $y_{s,t}$ and the $i$-th ensemble forecast $x_{i,s,t}$ at time point $t$ and station $s$ be defined as $r_{i,s,t} := y_{s,t} - x_{i,s,t}$. In case of the EUPPBench implementation of AR-EMOS, the index $i=1,\ldots,m$ is not referring to the $m$ individual members, but to mean and control forecast, thus we have  $m:=2$.
An autoregressive process of order $p_{i,s}$ is estimated separately for each forecast error time series $\{r_{i,s,t},t=1,\ldots,T\}$, $i=1, 2$, at station $s$. The fitted AR$(p_{i,s})$ processes are used to construct an AR-adjusted forecast ensemble $\widetilde{x}_{1,s,t}, \widetilde{x}_{2,s,t}$ defined as
\begin{align*}
  \widetilde{x}_{i,s,t}:=x_{i,s,t}+\widehat{r}_{i,s,t}=x_{i,s,t}+\widehat{a}_{i,s} + \sum_{j=1}^{p_{i,s}} \widehat{b}_{i,j,s}\big(\widehat{r}_{i,s,t-j} - \widehat{a}_{i,s}\big),
\end{align*}
where $\widehat{a}_{i,s}, \widehat{b}_{i,j,s}\in \mathbb{R}$, $j=1,\ldots,p_{i,s}$ are the fitted parameters of the AR$(p_{i,s})$ process, and $\widehat{r}_{i,s,t}$, $i=1, 2$, the corresponding residuals at station $s$ obtained from past observations $y_{s,t-j}$, see \cite{Moeller2016} for details.
The resulting AR-adjusted ensemble forecasts can be utilized further to construct a Gaussian predictive distribution using an approach that mimics distributional regression, where the distribution parameters $\mu_{s,t}$ and $\sigma_{s,t}$ at location $s$ of the normal distribution are not directly estimated using regression equations, but by utilizing the AR-adjusted ensemble forecasts and the fitted AR processes. Specifically, the location parameter $\mu_{s,t}$ of the normal distribution is estimated by the average of the AR-adjusted ensemble
$\widehat{\mu}_{s,t}:=\frac{1}{2}\sum\limits_{i=1}^{2}\widetilde{x}_{i,s,t}$.
The standard deviation $\sigma_{s,t}$ is obtained by combining the variance of the AR-process (longitudinal part) and the empirical variance of the AR-adjusted ensemble (cross-sectional part)  and is thus estimated as $\widehat{\sigma}_{s,t}:=\omega_s \widehat{\sigma}_{1,s,t}+(1-\omega_s) \widehat{\sigma}_{2,s,t}$,
where $\widehat{\sigma}_{1,s,t}:=\sqrt{\frac{1}{2}\sum\limits_{i=1}^{2} \gamma_{i,s,t}^2}$ is computed from the empirical variances $\gamma_{i,s,t}^2$ of the AR$(p_{i,s})$ process, $\widehat{\sigma}_{2,s,t}$ is the empirical standard deviation of the AR-adjusted forecasts $\widetilde{x}_{i,s,t}$ at station $s$, and $\omega_s\in[0,1]$ is a weight obtained by minimizing a proper scoring rule at station $s$, in this case the CRPS (see \Cref{sec:scoringrules}) of the predictive Gaussian distribution.
Within the EUPPBench comparison \citep{Demaeyer&2023}, the original implementation in the \texttt{R}-package \texttt{ensAR} \citep{Gross2018} had to be adapted to accommodate the needs of the EUPPBench data.
While the \texttt{ensAR} package utilizes a rolling training period, the implementation for the EUPPBench estimates the model only once from a static set of training data. This strategy is more appropriate due to the different time resolutions (twice a week vs. daily) of test and training data.
Additionally, the maximum allowed order for the AR-process was  constrained to $p_{i, s} = 15$ for $i=1,2$ and station $s$, to make the results more homogeneous for the benchmark comparison.
For details, see the documentation of the implementation in \cite{Moeller2023}.
As indicated by the above notation, the estimation of all  parameters of the AR-EMOS model is performed separately for each station $s$.

\subsection{Overview of the utilized postprocessing methods}

\Cref{tab:models overview} provides an overview of the estimation settings, including the number of models to be fitted for each approach.

\begin{table}[!ht]
  \centering
  \begin{tabular}{lllr}
    \toprule
    Model & Spatial estimation & Training window & Total number of model fits \\
    \midrule
    \textbf{DVQR}    & Station-specific & Rolling ($\pm 2$ weeks) & $(1 + 3) \times 52 \times 202 = 42,016$ \\
    \textbf{DRN}     & Pooled           & Full                    & $1$      \\
    \textbf{DVRN}    & Pooled           & Full                    & $3 \times 202 (229) + 1 = 607$      \\
    \textbf{AR-EMOS} & Station-specific & Full                    & $(2 + 2) \times 202 = 808$    \\
    \bottomrule
  \end{tabular}
  \caption{Overview of the compared models in terms of their spatial estimation strategy,  the type of training data used, as well as the total number of model fits. For DVRN, all 229 stations were used for training the marginal models, while it was evaluated on 202 stations.}
  \label{tab:models overview}
\end{table}

\section{Verification methods} \label{sec:verification}

Following  \cite{GneitingRaftery2007}, probabilistic forecasts should prioritize calibration (consistency with observed frequencies) before sharpness (concentration of the predictive distribution). We briefly review the methods used.

\subsection{Proper scoring rules} \label{sec:scoringrules}
Proper scoring rules \citep{GneitingRaftery2007} jointly assess calibration and sharpness by mapping a predictive cumulative distribution function $F$ and a verifying observation $y \in \mathbb{R}$ to a real number $S(F,y)$.
A widely used proper scoring rule is the continuous ranked probability score (CRPS; \citealp{Matheson1976}) defined by
\begin{align*}
\text{CRPS}(F,y):=\int\limits_{-\infty}^{\infty}(F(z)-\mathds{1}\{z\geq y\})^2\, \mathrm{d} z,\label{eq: CRPS1}
\end{align*}
where $F$ is the predictive distribution function, $y \in \mathbb{R}$ is the validating observation and $\mathds{1}$ stands for the indicator function.
For an $m$-member forecast ensemble $(x_1, \ldots, x_m)$ the predictive distribution is naturally represented by the empirical distribution function $F_{\mathrm{ens}}$ of the raw ensemble. Following \cite{Grimit2006}, the CRPS can be calculated in this case as
\begin{align*}
\text{CRPS}(F_{\mathrm{ens}},y)=\frac{1}{m}\sum\limits_{i=1}^{m}\vert y-x_i\vert - \frac{1}{2m^2}\sum\limits_{i=1}^{m}\sum\limits_{j=1}^{m}\vert x_i-x_j\vert.
\end{align*}
For a fair comparison of the raw forecast ensemble with the postprocessed forecast ensemble, we generate $m$ equidistant quantile forecasts $q_i:=F^{-1}\left(\frac{i}{m+1}\right)$, $i=1,\ldots, m$  from the quantile function $F^{-1}$ of the predictive distribution $F$.

Apart from the evaluation of probabilistic forecast distributions, it is also possible to condense these into point forecasts, e.g. by taking the mean, median, or any other desired functional associated with the predictive distribution $F$. In such a case, the absolute error and squared error
\begin{align*}
\text{AE}(F,y):=\vert F^{-1}(0.5)-y\vert,\quad
\text{SE}(F,y):=(\overline{F}-y)^2,
\end{align*}
which are based on the median forecast $F^{-1}(0.5)$ and mean forecast $\overline{F}$ respectively, both lead to proper scoring rules.

\subsection{Mean scores and skill scores}
In order to quantify the overall forecast performance of a model with respect to a proper scoring rule, we calculate its mean score \citep{GneitingRaftery2007}. For this, let $F_i$ denote the predictive distribution issued from a model $\mathcal{M}$ with associated verifying observation $y_i$ for $i=1,\ldots, n$ future events. Then, the mean score with respect to scoring rule $S$ is defined as
\begin{align*}
    \overline{S}_{\mathcal{M}}:=\frac{1}{n}\sum\limits_{i=1}^{n}S(F_i,y_i).
\end{align*}
We evaluate forecasts using mean CRPS ($\overline{\mathrm{CRPS}}$), mean absolute error ($\overline{\mathrm{AE}}$), and mean squared error ($\overline{\mathrm{SE}}$). To measure the relative improvement of model $\mathcal{M}$ over a reference model $\mathcal{M}_{\mathrm{ref}}$, we use the skill score \citep{Murphy1973}, defined as
\begin{align*}
    SS_{\mathcal{M}}:=1-\frac{\overline{S}_{\mathcal{M}}}{\overline{S}_{\mathcal{M}_{\mathrm{ref}}}}.
\end{align*}

\subsection{Calibration and sharpness}

Forecast calibration can be visually assessed using rank or probability integral transform (PIT) histograms. By the probability integral transform, if $Y$ follows a continuous cumulative distribution function $F$ ($Y \sim F$), then $\operatorname{PIT} = F(Y)$ is standard uniformly distributed. Thus, if observations $y$ are drawn from the predictive distribution $F$, their PIT values should be uniform on $[0,1]$, with deviations indicating miscalibration \citep{Dawid1984, GneitingRaftery2007}.
Deviations from uniformity in a PIT histogram can also be quantified by the reliability index $\Delta$, defined as
\begin{align*}
    \Delta := \sum_{j=1}^{m+1} \Big| \zeta_j - \frac{1}{m+1} \Big|,
\end{align*}
where $\zeta_j$ is the observed relative frequency of rank $j$ \citep{DelleMonache&2006}.
Following \cite{Demaeyer&2023}, the spread-error ratio is defined as
\begin{align*}
    \mathrm{SER}:=\frac{\overline{\mathrm{sd}}}{\sqrt{\overline{\mathrm{SE}}}},
\end{align*}
where $\overline{\mathrm{sd}}:=\frac{1}{n}\sum_{i=1}^{n}\mathrm{sd}_i$ is the average ensemble standard deviation and $\sqrt{\overline{\mathrm{SE}}}$ is the root mean squared error across $n$ events. Here, $\mathrm{SER} < 1$ ($> 1$) indicates underdispersion (overdispersion), and $\mathrm{SER} = 1$ is necessary but not sufficient for reliability.
Calibration can also be evaluated via the empirical coverage of $(1-\alpha)\times 100\%$ central prediction intervals \citep{GneitingRaftery2007}—the percentage of observations between the $\alpha/2$ and $1-\alpha/2$ predictive quantiles. Ideally, empirical coverage ($\overline{\mathrm{Coverage}}$) equals the nominal level $(1-\alpha)\times 100\%$, where $\alpha\in(0,1)$ is chosen to match the nominal coverage of an $m$-member raw ensemble, $(m-1)/(m+1)\times 100\%$. Average interval width ($\overline{\mathrm{Width}}$) additionally measures sharpness.

\subsection{Testing for statistical significance}

To assess whether performance differences between two competing models are statistically significant, we apply the Diebold-Mariano test \citep{Diebold1995, gneiting2014probabilistic} station-wise to the verification series of CRPS values for each model pair. To control the false discovery rate from multiple testing across stations and model pairs \citep{Wilks2016}, we apply the Benjamini-Hochberg procedure \citep{Benjamini1995} at a significance level of $\alpha=0.05$.

\section{Results} \label{sec:results}

In the following, the results of a case study are presented, comparing the three models DRN, DVQR, and AR-EMOS with the novel DVRN method.
For a fair comparison, all postprocessing methods are evaluated on the same set of forecast cases, where a forecast case is defined by a unique station--valid-date pair. The forecast outputs of DVRN, DVQR, and DRN contain 166{,}033 cases at 229 stations for valid dates between 2 January 2017 and 1 January 2019. Since AR-EMOS predictions are not available for all of these cases, we restrict the analysis to the intersection of station--date pairs for which forecasts from all four methods and the corresponding verifying observations are available.
This common evaluation set contains $143{,}413$ forecast cases, covering 202 stations and 715 valid dates from 17 January 2017 to 1 January 2019. Due to missing forecasts for some station--date combinations, the common evaluation set does not comprise all $202\times715=144{,}430$ possible cases, but only the $143{,}413$ cases available for all four methods. All results reported below are based on this identical common evaluation set.

\subsection{Aggregated results over stations for the test dates}

The first part of the analysis considers verification metrics aggregated across all stations and dates in the test set. \Cref{tab:final_overall_results} summarizes the verification scores introduced in \Cref{sec:verification} for the four competitor models. The new DVRN model exhibits the best performance in terms of $\overline{\mathrm{CRPS}}$, $\overline{\mathrm{AE}}$, $\sqrt{\overline{\mathrm{SE}}}$, $\mathrm{SER}$ and $\overline{\mathrm{Coverage}}$, only with regard to $\overline{\mathrm{Width}}$ it performs worse. However, $\overline{\mathrm{Width}}$ becomes more relevant subject to calibrated probabilistic forecasts. DVQR and AR-EMOS perform quite similarly, where DVQR performs better than AR-EMOS in three of the six metrics. Moreover, DRN performs worst with regard to the mean verification scores given in \Cref{tab:final_overall_results} . These results indicate that the Gaussian assumption for the predictive distribution made in the DRN model might not be met in the given data. The time and space dependent mixtures of Gaussian and rotated Clayton pair-copulas allow DVRN to adapt its dependence structure to different forecast conditions and accommodate asymmetric tail dependence. This flexibility  contributes to DVRN's better performance in this application.

\begin{table}[ht]
  \centering
  \begin{tabular}{lcccccc}
    \toprule
    \textbf{Model} & $\overline{\mathrm{CRPS}}$ &  $\overline{\mathrm{AE}}$ &  $\sqrt{\overline{\mathrm{SE}}}$  & SER & $\overline{\mathrm{Coverage}}$ & $\overline{\mathrm{Width}}$ \\
    \midrule
    AR-EMOS & 1.017 & 1.423 & 1.954 & 0.889 & 95.717 & 7.623 \\
    DVQR & 1.014 & 1.426 & 1.917 & 0.925 & 95.713 & 7.816 \\
    DRN & 1.036 & 1.454 & 1.954 & 0.840 & 94.512 & \textbf{7.206} \\
    DVRN & \textbf{1.002} & \textbf{1.400} & \textbf{1.881} & \textbf{0.938} & \textbf{96.267} & 7.895 \\
    \bottomrule
  \end{tabular}
  \caption{Mean verification scores for each model, averaged across all common station-date cases in the test set.}
  \label{tab:final_overall_results}
\end{table}

\begin{figure}[h!]
  \centering
  \includegraphics[scale = 0.55]{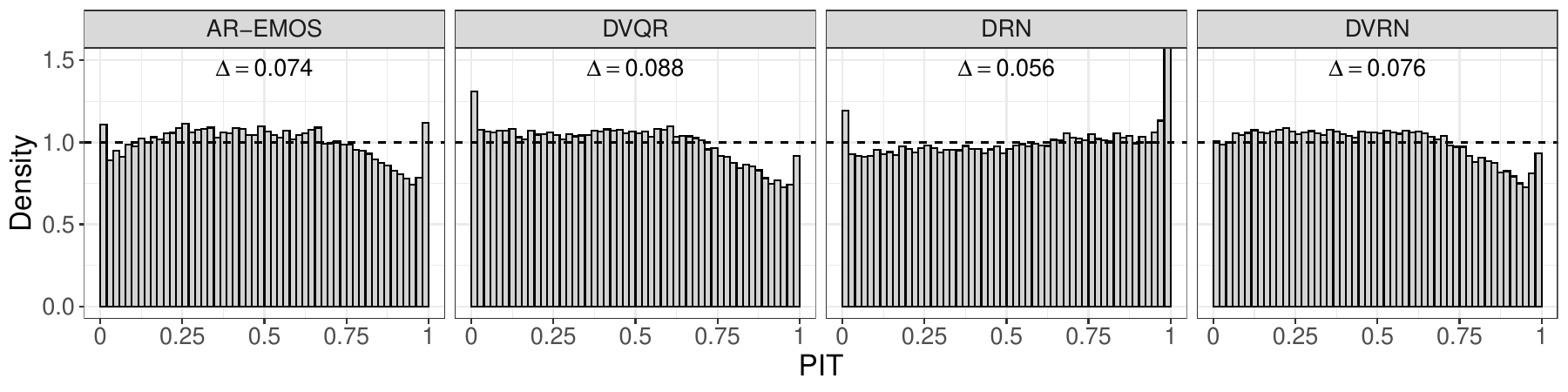}
  \caption{PIT histograms including the reliability index for each model, with PIT values aggregated over all common station-date cases in the test set.}
  \label{fig: pit}
\end{figure}

\Cref{fig: pit} presents PIT histograms and corresponding reliability indices of the four methods, aggregated over all common station-date cases in the test set.
DVQR has the highest reliability index (0.088), followed by DVRN and AR-EMOS (with similar values 0.076 for DVRN and 0.074 for AR-EMOS) and DRN has the lowest value (0.056).
With regard to the shape of the PIT histogram, AR-EMOS shows a combination of a hump shape with strongly over-populated first and last bin. DVQR shows a skewed behavior in addition to an overpopulated first bin, thus indicating a forecast bias. The DRN histogram also exhibits a skewed behavior, and the first and last bins are overpopulated with the final bin showing an extreme over-occupation. The new DVRN method shows a better overall calibration, since its PIT histogram appears more uniform for a majority of bins than those of the other three models, with only the rightmost bins being underpopulated.

\subsection{Station-wise results} \label{sec:stationwise}

\begin{figure}[h!]
  \centering
  \includegraphics[width=.8\textwidth]{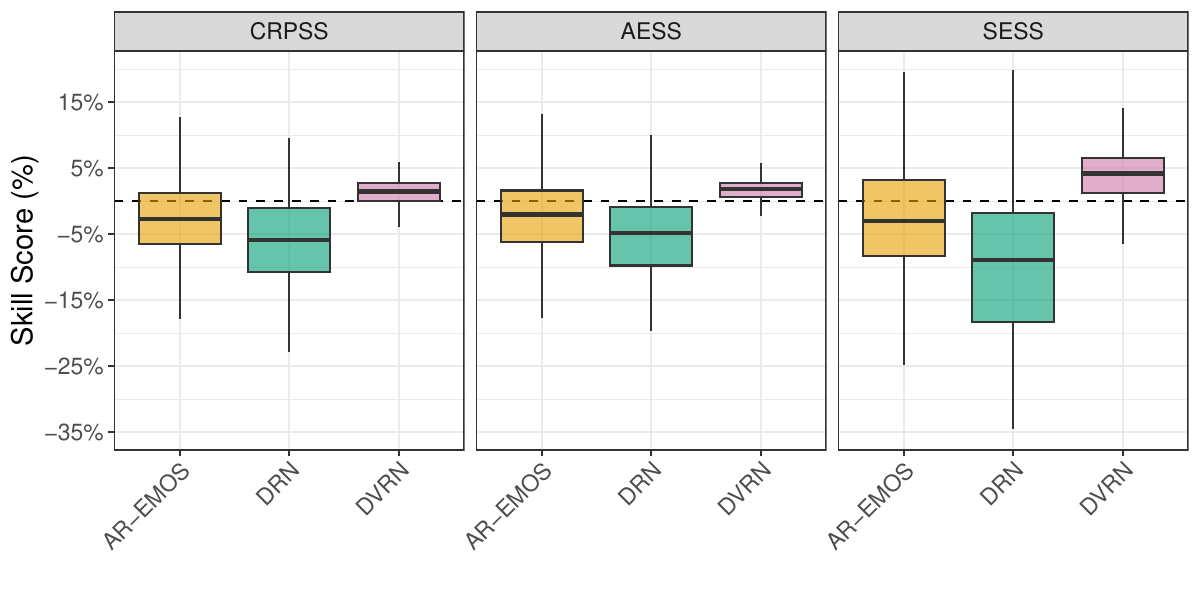}
  \caption{Boxplots of station-based skill scores $SS_{\cal{M}}$  for CRPS (CRPSS), AE (AESS) and SE (SESS) with DVQR as reference model.}
  \label{fig: skillscores}
\end{figure}

This section presents station-wise results based on skill scores and Diebold--Mariano (DM) tests to quantify the improvement of a method over another and to investigate which differences (in terms of CRPS) are statistically meaningful.
\Cref{fig: skillscores} shows boxplots of the station-wise CRPS, AE, and SE skill scores (denoted as CRPSS, AESS, and SESS, respectively) for AR-EMOS, DRN, and DVRN using DVQR as reference model. DVRN achieves positive skill scores for all three metrics at more than $75\%$ of the stations, demonstrating consistent improvements over DVQR of up to approximately $8\%$ in CRPSS and AESS, and up to $15\%$ in SESS. In contrast, AR-EMOS yields negative skill scores at over $60\%$ of the stations across all three measures, while DRN performs even worse, exhibiting negative values at more than $75\%$ of the stations and positive values at only a few locations. Overall, DVRN clearly outperforms DVQR at the majority of stations.

To assess whether the station-wise differences in CRPS are statistically significant, pairwise Diebold--Mariano tests are performed separately at each of the 202 stations for all six pairs of postprocessing methods. For a given pair of models, the test is based on the time series of station-wise CRPS differences in the common evaluation period.
The resulting station-wise \(p\)-values are adjusted using the Benjamini--Hochberg procedure separately within each model pair at a significance level of \(\alpha=0.05\). We see, for example, that DVRN has significantly lower CRPS for $51.49 \%, 33.66 \%$ and $67.82 \%$ of the stations compared to AR-EMOS, DVQR and DRN, respectively. Looking at the final column, we see that DRN has a significantly lower CRPS than DVRN for $14.85 \%$ of the stations. For DVQR, the percentage compared to DVRN is $1.98\%$, and for AR-EMOS compared to DVRN the percentage is $19.31\%$.
This means that there are only a few stations where one of the three benchmark methods actually shows a significant improvement over the new DVRN model, indicating its superior performance.

\begin{figure}[ht]
  \centering
  \includegraphics[scale = 0.6]{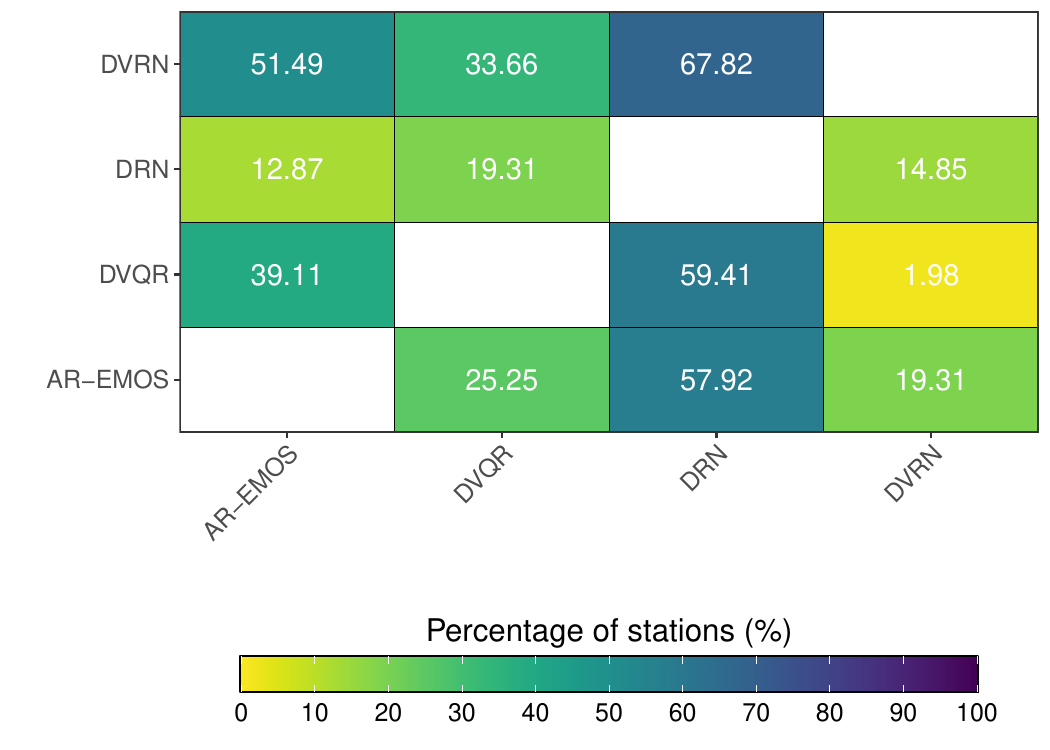}
  \caption{Percentage of stations for which the model in the row achieves a statistically significantly lower CRPS than the model in the column according to pairwise Diebold--Mariano tests. For each model pair, Benjamini--Hochberg adjustment is applied across the station-wise \(p\)-values. A significance level of \(\alpha=0.05\) is used.}
  \label{fig: sig_table}
\end{figure}

\subsection{Performance across station-altitude regimes}

The altitudes of the considered stations exhibit a large variation, while also showing some spatial pattern. Therefore, an additional analysis of the performance across altitude regimes is carried out to get further insight into the behavior of the  models. For this, five groups of altitude levels \(B_1,\ldots,B_5\), ranging from low to high altitudes, were defined.
To investigate whether the station-level winner pattern from \Cref{sec:stationwise} is further governed by altitude regimes, we re-arrange our station-wise results separately within each of the five altitude groups.
\Cref{tab:final_station_winners_by_altitude} reports the number and proportion of stations for which a model achieves the lowest mean CRPS over the common test dates, with respect to each of the five altitude groups.

\begin{table}[htbp]
  \centering
  \resizebox{\textwidth}{!}{
  \begin{tabular}{l r r r r r r r r r}
    \toprule
    & & \multicolumn{2}{c}{\textbf{AR-EMOS}} & \multicolumn{2}{c}{\textbf{DVQR}} & \multicolumn{2}{c}{\textbf{DRN}} & \multicolumn{2}{c}{\textbf{DVRN}} \\
    \cline{3-4} \cline{5-6} \cline{7-8} \cline{9-10}
    \textbf{Altitude group (m)} & \textbf{Stations} & \textbf{Wins (\#)} & \textbf{Prop. (\%)} & \textbf{Wins (\#)} & \textbf{Prop. (\%)} & \textbf{Wins (\#)} & \textbf{Prop. (\%)} & \textbf{Wins (\#)} & \textbf{Prop. (\%)} \\
    \midrule
    $B_1:\ [-4.3,\, 47.8]$ & 44 & \textbf{29} & \textbf{65.9} &  3 & 6.8 &  1 & 2.3 & 11 & 25.0  \\
    $B_2:\ [48.2,\, 334.0]$   & 45 & 11 & 24.4 &  3 & 6.7 &  1 & 2.2 & \textbf{30} & \textbf{66.7} \\
    $B_3:\ [336.0,\,485.0]$  & 41 & 8 & 19.5 & 6 & 14.6 & 2 & 4.9
    & \textbf{25} & \textbf{61.0} \\
    $B_4:\ [490.0,\,1144.0]$ & 35 & 3 & 8.6 & 9 & 25.7 & 2 & 5.7
    & \textbf{21} & \textbf{60.0} \\
    $B_5:\ [1190.0,\, 3572.0]$& 37 & 2 & 5.4 & \textbf{22} & \textbf{59.5} &  0 & 0.0 & 13 & 35.1 \\
    \bottomrule
  \end{tabular}
  }
  \caption{Station-level mean CRPS winners by altitude group. Proportions are calculated relative to the number of stations within each group.}
  \label{tab:final_station_winners_by_altitude}
\end{table}

\Cref{tab:final_station_winners_by_altitude} outlines that the station-winner distribution changes across altitude groups. In the lowest-altitude group \(B_1\), AR-EMOS is the most frequent winner, attaining the lowest mean CRPS at \(29\) of \(44\) stations, while DVRN wins at \(11\) stations (\(25\,\%\)).
From \(B_2\) onward, the pattern reverses strongly in favor of DVRN. Consequently, DVRN is a significant winner for group $B_2$, $B_3$ and $B_4$ with a percentage of 66.7\%, 61\% and 60\%, respectively. For the highest-altitude group $B_5$, DVQR performs the best for the majority of stations, followed by DVRN.

\begin{table}[htbp]
  \centering
  \small
  \setlength{\tabcolsep}{7pt}
  \begin{tabular}{l r r r r r r}
    \toprule
    \textbf{Altitude group (m)} & \textbf{Stations} & \textbf{Cases} & \textbf{AR-EMOS} & \textbf{DVQR} & \textbf{DRN} & \textbf{DVRN} \\
    \midrule
    $B_1:\ [-4.3,47.8]$ & 44 & 31048 & \textbf{0.726} & 0.891 & 0.783 & 0.875 \\
    $B_2:\ [48.2,334.0]$ & 45 & 31949 & \textbf{0.802} & 0.820 & 0.847 & \textbf{0.802} \\
    $B_3:\ [336.0,485.0]$ & 41 & 29226 & 0.992 & 0.981 & 1.022 & \textbf{0.965} \\
    $B_4:\ [490.0,1144.0]$ & 35 & 24966 & 1.135 & 1.079 & 1.158 & \textbf{1.066} \\
    $B_5:\ [1190.0,3572.0]$ & 37 & 26224 & 1.541 & \textbf{1.372} & 1.465 & 1.377 \\
    \bottomrule
  \end{tabular}
  \caption{Mean CRPS over test time points of DVRN, DVQR, AR-EMOS and DRN across the five
  station-altitude groups. Bold values indicate
  the best-performing method within each altitude group.}
  \label{tab:altitude_results}
\end{table}

Comparing the magnitudes of the CRPS in Table \Cref{tab:altitude_results}, we see that DVRN is the best-performing method in three of the five altitude groups, namely $B_2$ (equal to AR-EMOS), $B_3$ and $B_4$.
Furthermore, AR-EMOS achieves the lowest mean CRPS in the lowest-altitude group \(B_1\), whereas DVQR performs best in the highest-altitude group ($B_5$).
However, in the highest-altitude group $B_5$ DVRN is close to DVQR, while this is not the case for the lowest-altitude group $B_1$. For $B_1$, DRN performs second best, but for all other altitude groups it is the worst performer. This indicates that non-Gaussian regression models are especially beneficial in higher altitude groups.

\begin{figure}[!ht]
  \centering
  \includegraphics[scale = 0.55]{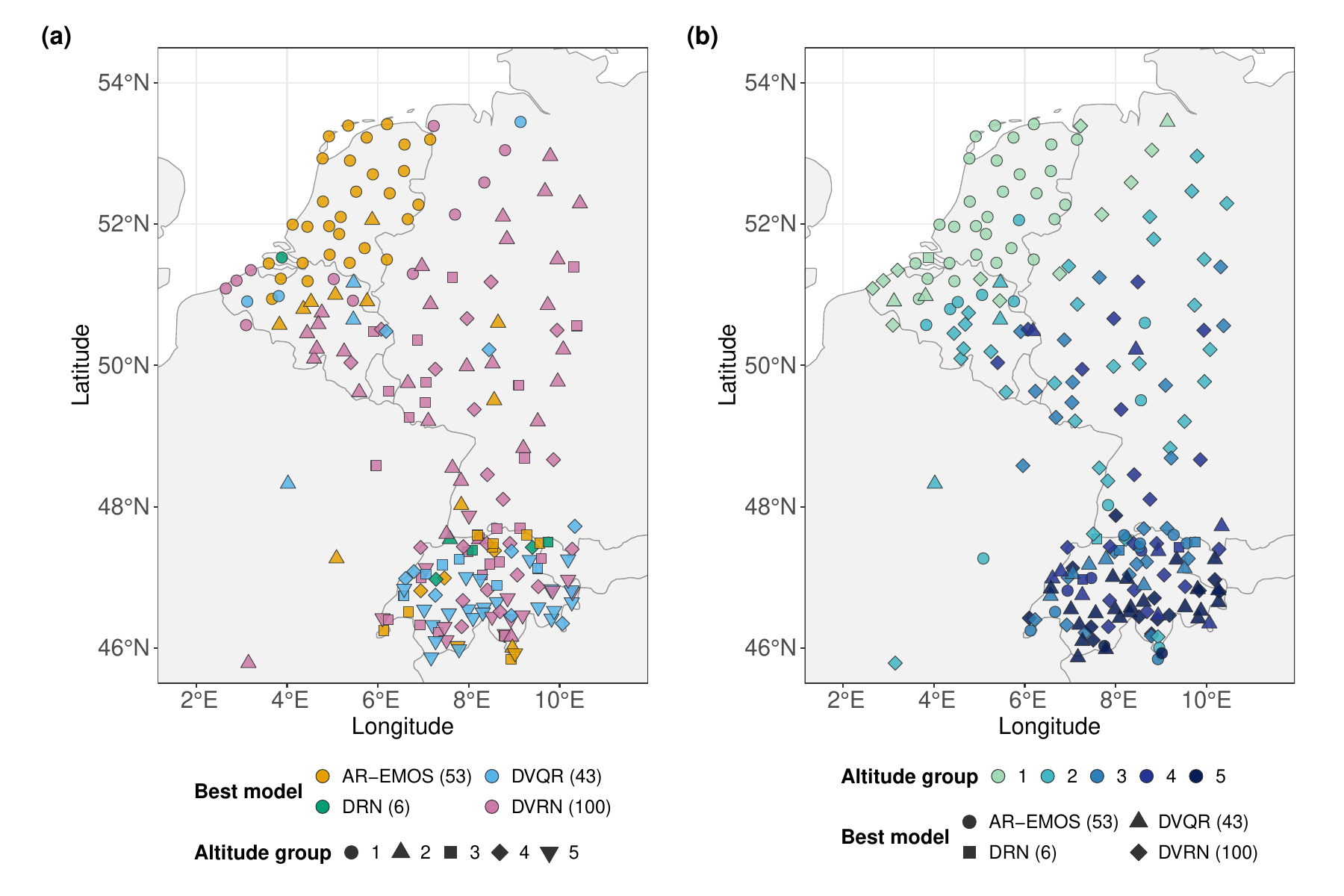}
  \caption{(a) Best model in terms of mean CRPS  over test time points at each station is color-coded. The symbol type indicates the altitude group. (b) Altitude group is color-coded. The symbol type indicates the winning model. For both maps, the numbers in brackets give the number of stations at which the respective model performs best in terms of mean CRPS.}
  \label{fig: map}
\end{figure}

\Cref{fig: map} combines the station-wise model comparison with the classification into altitude groups using spatial maps. It shows two perspectives on the results in space: While panel (a) color-codes the model, panel (b) color-codes the altitude group. In panel (a) a spatial structure for the best-performing models is visible. For example, AR-EMOS performs best at many coastal stations in the Netherlands (having lower altitude), while the copula based DVQR and DVRN (allowing for non-Gaussian dependence) tend to perform best at stations in Germany and most stations in Switzerland close to the Alps (having higher altitude). More specifically, DVRN performs best at 100 out of 202 stations, while the other methods have much lower numbers, especially the DRN model. Panel (b) clearly outlines the spatial distribution of the stations within the altitude groups, low-altitude groups in costal regions, and high-altitude groups near the alps. In this representation, it becomes once more obvious that the copula based approaches perform best in the higher altitude groups (triangle or diamond shape and dark blue colors), while AR-EMOS exhibits good performance in regions of low altitude (circle and green color).

\begin{figure}[!ht]
  \centering
  \includegraphics[width=0.98\textwidth]{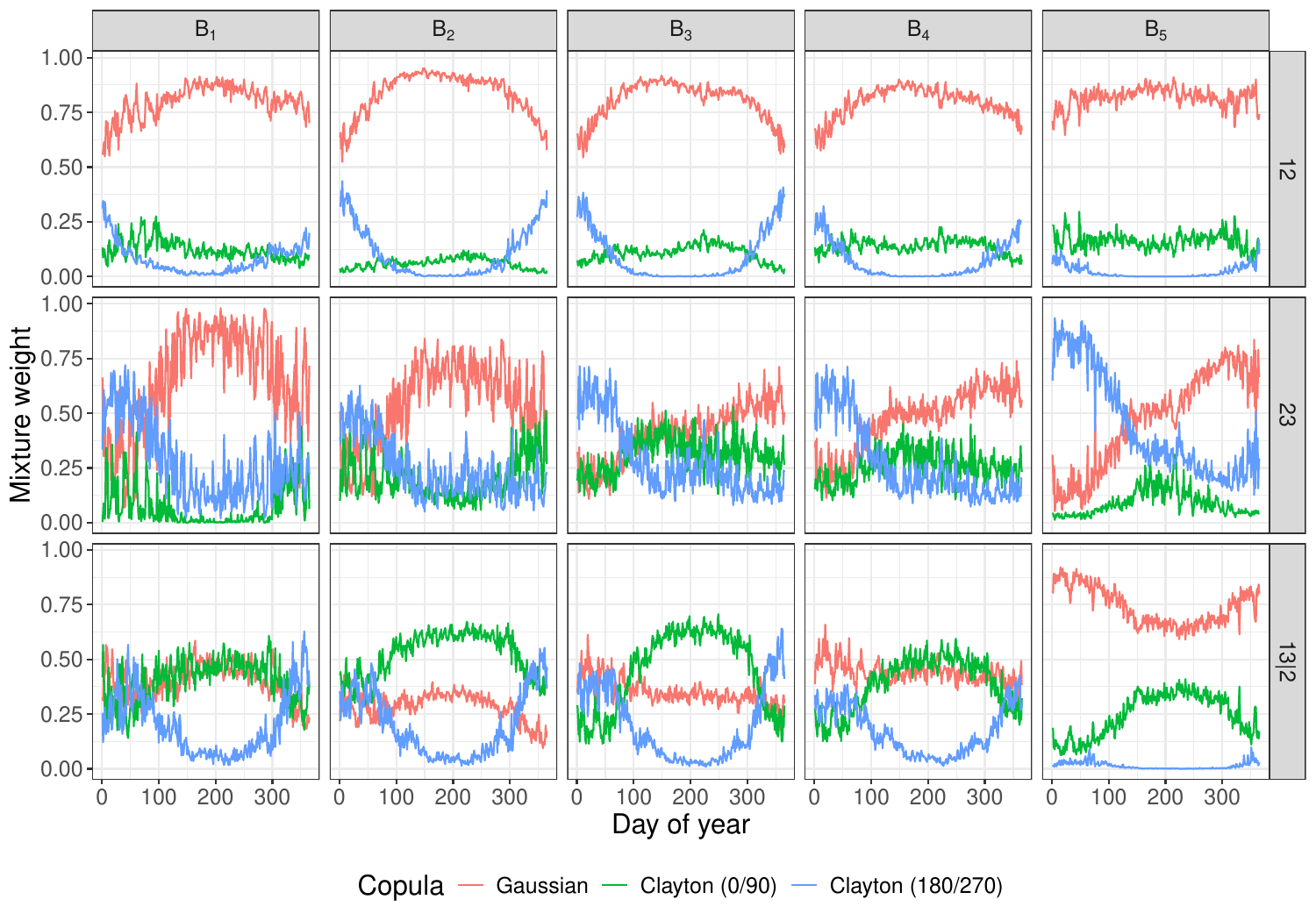}
  \caption{Daily averaged (over stations within altitude groups) mixture weights for DVRN for the five station-altitude groups. Columns correspond to altitude groups \(B_1,\ldots,B_5\), while rows correspond to D-vine pairs $(V_{s, t}, \Ensu_{s, t}) = 12$, $(\Ensu_{s, t}, W_{s, t}) = 23$  and $(V_{s, t}, W_{s, t}; \Ensu_{s, t}) = 13\mid2$. The colors of the weight curves represent the Gaussian, Clayton \((0^\circ/90^\circ)\), and Clayton \((180^\circ/270^\circ)\) components.}
  \label{fig:dvrn_mixture_weights_altitude}
\end{figure}

Finally, we investigate which pair-copula families were selected by the DVRN model.
\Cref{fig:dvrn_mixture_weights_altitude} shows the temporal evolution of the three pair-copula mixture weights separately for the five altitude groups. For the pair $(V_{s, t}, \Ensu_{s, t})$, linking the observation and the ensemble mean, the Gaussian component dominates across all altitude groups, although the rotated Clayton components receive additional weight during winter periods. The pair $(\Ensu_{s, t}, W_{s, t})$ linking the ensemble mean and spread, exhibits a much more variable mixture structure, with frequent changes in the relative weights of the three components. Here, Clayton components play a more dominant role.  For the conditional variable pair
$(V_{s, t}, W_{s, t}; \Ensu_{s, t})$
 the Clayton $(0,90)$ component is dominant in summer periods in most altitude groups. Overall, it shows that non Gaussian dependence structures are selected and some time pattern can be represented by the DVRN model.

\section{Conclusion and outlook} \label{sec:outlook}

We propose a new method that extends the flexible D-vine regression in two ways. First, we allow for a mixture of bivariate copula families using a Gaussian copula together with two sign adaptive Clayton copulas in the underlying D-vine. This allows for non-symmetric tail dependence coefficients through the Clayton components and zero tail dependence coefficients through the Gaussian component. The second extension is that we build a neural network for the parameters
of the pair copulas as well as for the mixture weights allowing the influence of spatial and time dependent covariates.
This novel DVRN approach is then applied to the task of postprocessing of temperature forecasts. To evaluate the performance a subset of 202 European weather stations of the EUPPBench dataset from \cite{Demaeyer&2023} is utilized and compared to three previously known approaches: DVQR \citep{kraus2017d}, DRN \citep{Rasp2018} and AR-EMOS \citep{Moeller2016}.
While DVQR and AR-EMOS are fitted station specific, the neural network based models are fitted for all stations jointly. For the novel DVRN the ensemble mean based on all perturbed ensemble forecasts including the control forecast and the ensemble standard deviation are used as variables in a three dimensional D-vine to build the predictive distribution for the temperature forecasts. Additionally, the covariates for the neural network have been carefully chosen. It uses spatial information such as latitude and longitude as well as altitude and lagged information over past times.

For the performance evaluation we utilized a wide range of commonly used metrics such as CRPS, the absolute and squared error and derived mean and skill scores. Calibration and sharpness of the predictive distributions are visualized using the probability integral transform as well as the reliability index and spread-error ratio. Finally, to assess if a model is statistically better than a reference model, a Diebold-Mariano approach with Benjamini-Hochberg correction is applied. Performance results were evaluated in a pooled manner using averages over stations and time points in the test data as well as station specific averaging only over time points. The results for both aggregation levels  show a superior performance of DVRN. Especially, DRN is inferior, showing that an underlying conditional Gaussian distribution is insufficient for this data application.
To get further insight into the effect of the altitude on the model performance, we stratified the data into five altitude regimes. For the lowest altitude group the AR-EMOS model is better than DVRN, while for higher altitudes DVRN remains the best performer in this data set. This indicates that the performance might change over altitudes.

In this paper we restricted our attention to the forecast of temperature. However, we plan in the future to investigate these copula based neural network approaches for other weather quantities, such as wind speed, pressure, and precipitation. For precipitation modeling approaches the account  for zero inflation is needed. For vine distributions this extension was developed in \cite{funk2026towards} and provides a starting point. A further useful extension would be to consider the joint postprocessing of several forecast variables  as considered by \citet{Jobst&2024b} for lead-time dependent surface temperature forecasts. First multivariate vine based regression models were developed in \cite{buchner2026bivariate} for bivariate wind vectors and currently investigated in higher dimensions by \citet{buchner_multivariate}.

\section*{Data Availability Statement}
The data is available as described in \citet{Demaeyer&2023}. Code for the AR-EMOS and DRN from the EUPPBench is also available according to the sources provided in \citet{Demaeyer&2023}. Code for the DVQR and DVRN are available upon request from the authors.

\section*{Acknowledgments}
Annette M\"oller, Ferdinand Buchner and Claudia Czado acknowledge support by Deutsche Forschungsgemeinschaft (DFG) Grant No. 520017589.
During the preparation of this work, the authors used large language models in order to improve the readability and language of the manuscript, as well as to assist with writing code and producing figures. After using these tools, the authors reviewed and edited the content as needed and take full responsibility for the content of the publication.

\bibliographystyle{abbrvnat}
\bibliography{references}

@article{Bauer&2015,
  title={The quiet revolution of numerical weather prediction.},
  author={Bauer, P. and Thorpe, A. and Brunet, G.},
  journal={Nature},
  volume={525},
  number={7567},
  pages={47--55},
doi={10.1038/nature14956},
  year={2015}
}

@article{Brotzge&2023,
author = {Brotzge, Jerry and Berchoff, Don and Carlis, DaNa and Carr, Frederick and Carr, Rachel and Gerth, Jordan and Gross, Brian and Hamill, Thomas and Haupt, Sue and Jacobs, Neil and Mcgovern, Amy and Stensrud, David and Szatkowski, Gary and Szunyogh, Istvan and Wang, Xuguang},
year = {2023},
pages = {E698-E705},
title = {Challenges and Opportunities in Numerical Weather Prediction},
volume = {104},
journal = {Bulletin of the American Meteorological Society},
doi = {10.1175/BAMS-D-22-0172.1}
}

@article{buchner_multivariate,
    author = {Buchner, F. and Czado, C.},
    title = {Identifying risky flight landings using multivariate vine copula based regression models},
    journal = {Under revision},
    year = {2026} 
}

@Article{Benjamini1995,
  author    = {Yoav Benjamini and Yosef Hochberg},
  journal   = {Journal of the Royal Statistical Society: Series B (Methodological)},
  title     = {Controlling the False Discovery Rate: A Practical and Powerful Approach to Multiple Testing},
  year      = {1995},
  number    = {1},
  pages     = {289--300},
  volume    = {57},
  doi       = {10.1111/j.2517-6161.1995.tb02031.x},
  publisher = {Wiley},
}

@book{czado2019,
  author = {Czado, Claudia},
  title =	 {Analyzing dependent data with vine copulas: A practical guide with R},
  publisher = {Springer},
doi={10.1007/978-3-030-13785-4},
  year =	 2019,
  note = {Lecture Notes in Statistics 222}
}

@article{czado2022vine,
  title={Vine copula based modeling},
  author={Czado, Claudia and Nagler, Thomas},
  journal={Annual Review of Statistics and Its Application},
  volume={9},
  number={1},
  pages={453--477},
  year={2022},
  doi={10.1146/annurev-statistics-040220-101153},
  publisher={Annual Reviews Inc.}
}

@Article{Dawid1984,
  author    = {A. P. Dawid},
  journal   = {Journal of the Royal Statistical Society, Series A},
  title     = {Present Position and Potential Developments: Some Personal Views: Statistical Theory: The Prequential Approach},
  year      = {1984},
  number    = {2},
  pages     = {278-292},
  volume    = {147},
  doi       = {10.2307/2981683},
  publisher = {{JSTOR}},
}

@article{DelleMonache&2006,
  author =	 {{Delle Monache}, Luca and Hacker, Joshua P. and
                  Zhou, Yongmei and Deng, Xingxiu and Stull, Roland
                  B.},
  doi =		 {10.1029/2005JD006917},
  journal =	 {Journal of Geophysical Research},
  pages =	 {D24307},
  title =	 {{Probabilistic aspects of meteorological and ozone
                  regional ensemble forecasts}},
  volume =	 111,
  year =	 2006
}

@article{Demaeyer&2023,
    author = {Demaeyer, J. and Bhend, J. and Lerch, S. and Primo, C. and Van Schaeybroeck, B. and Atencia, A. and Ben Bouall\`{e}gue, Z. and Chen, J. and Dabernig, M. and Evans, G. and Faganeli Pucer, J. and Hooper, B. and Horat, N. and Jobst, D. and Merše, J. and Mlakar, P. and M\"{o}ller, A. and Mestre, O. and Taillardat, M. and Vannitsem, S.},
    title = {The {EUPPB}ench postprocessing benchmark dataset v1.0.},
    journal = {Earth Systems Science Data},
    volume = {15},
    pages = {2635--2653},
    doi = {10.5194/essd-15-2635-2023},
    year = {2023}
}

@Article{Diebold1995,
  author    = {Francis X. Diebold and Roberto S. Mariano},
  journal   = {Journal of Business {\&} Economic Statistics},
  title     = {Comparing Predictive Accuracy},
  year      = {1995},
  number    = {3},
  pages     = {253--263},
  volume    = {13},
  doi       = {10.1080/07350015.1995.10524599},
  publisher = {Informa {UK} Limited},
}

@incollection{Moeller2026,
author="M{\"o}ller, Annette
and Jobst, David
and Buchner, Ferdinand",
editor="Nagler, Thomas
and Kurowicka, Dorota
and Cooke, Roger
and Joe, Harry",
title="Vine Copula-Based Probabilistic Weather Forecasting: Review, Challenges, and Future Work",
bookTitle="Statistical Dependence Modeling: Festschrift in Honor of Claudia Czado",
year="2026",
publisher="Springer Nature Switzerland",
address="Cham",
pages="283--315",
isbn="978-3-032-14252-8",
doi="10.1007/978-3-032-14252-8_12",
}

@mastersthesis{Seisopoulos,
	author = {Ioannis Konstantinos Seisopoulos},
	title = {Utilising neural networks for estimating two and three dimensional vine copulas allowing for changing dependence },
	year = {2026},
        school = {Technische Universität München},
        month = {Jan},
        address = {Garching b. München},
        pages = {162},
        url={https://mediatum.ub.tum.de/doc/1840632/1840632.pdf},
        language = {en}	
}

@Article{Grimit2006,
  author    = {E. P. Grimit and T. Gneiting and V. J. Berrocal and N. A. Johnson},
  journal   = {Quarterly Journal of the Royal Meteorological Society},
  title     = {The continuous ranked probability score for circular variables and its application to mesoscale forecast ensemble verification},
  year      = {2006},
  number    = {621C},
  pages     = {2925--2942},
  volume    = {132},
  doi       = {10.1256/qj.05.235},
  publisher = {Wiley},
}

@article{gneiting2014probabilistic,
  title={Probabilistic forecasting},
  author={Gneiting, Tilmann and Katzfuss, Matthias},
  journal={Annual Review of Statistics and Its Application},
  volume={1},
  pages={125--151},
doi={10.1146/annurev-statistics-062713-085831},
  year={2014},
 }

@article{GneitingRaftery2005,
  author =	 {Gneiting, T. and Raftery, A. E.},
  year =	 2005,
  title =	 {Weather forecasting with ensemble methods},
  journal =	 {Science},
  volume =	 310,
  doi = {10.1126/science.1115255},
  pages =	 {248--249}
}

@article{GneitingRaftery2007,
  title={Strictly proper scoring rules, prediction, and estimation},
  author={Gneiting, Tilmann and Raftery, Adrian E},
  journal={Journal of the American statistical Association},
  volume={102},
  number={477},
  pages={359--378},
  year={2007},
  doi = {10.1198/016214506000001437},
  publisher={Taylor \& Francis}
}

@article{gneiting2005calibrated,
  title={Calibrated probabilistic forecasting using ensemble model output statistics and minimum CRPS estimation},
  author={Gneiting, Tilmann and Raftery, Adrian E and Westveld, Anton H and Goldman, Tom},
  journal={Monthly Weather Review},
  volume={133},
  number={5},
  pages={1098--1118},
doi={10.1175/MWR2904.1},
  year={2005},
  publisher={American Meteorological Society}
}

@manual{Gross2018,
  author  = {Gro{\ss}, J\"urgen and M\"oller, Annette},
  title   = {ens{AR}: autoregressive postprocessing methods for ensemble forecasts},
  url     = {https://github.com/JuGross/ensAR},
  note = {R package version 0.2.0.9000},
  version = {0.2.0.9000},
  year    = {2019},
}

@article {HamillColucci1997,
  author =	 "Hamill, T.~M. and Colucci, S.~J.",
  title =	 "Verification of {E}ta-{RSM} short-range ensemble
                  forecasts",
  journal =	 "Monthly Weather Review",
  year =	 1997,
  volume =	 125,
  pages =	 {1312--1327},
  doi = {10.1175/1520-0493(1997)125<1312:VOERSR>2.0.CO;2},
}

@article{Hersbach&2020,
  title={The {ERA5} global reanalysis.},
  author={Hersbach, H. and Bell, B. and Berrisford, P. and Hirahara, S. and Horányi, A. and  Muñoz-Sabater, J. and Nicolas, J. and Peubey, C. and Radu, R. and Schepers, D. and Simmons, A. and Soci, C. and Abdalla, S. and Abellan, X. and Balsamo, G. and Bechtold, P. and Biavati, G. and Bidlot, J. and Bonavita, M. and De Chiara, G. and Dahlgren, P. and Dee, D. and Diamantakis, M. and
Dragani, R. and Flemming, J. and Forbes, R. and Fuentes, M. and Geer, A. and Haimberger, L. and Healy, S. and Hogan, R.J. and Hólm, E. and Janisková, M. and Keeley, S. and Laloyaux, P. and Lopez, P. and Lupu, C. and Radnoti, G. and de Rosnay, P. and Rozum, I. and Vamborg, F. and Villaume, S. and Thépaut, J.-N.},
  journal={Quarterly J. Royal Meteorol. Soc.},
  volume={146},
  number={730},
  doi={10.1002/qj.3803},
  pages = {1999--2049},
  year={2020}
}

@article{jobst2023d,
  title={D-vine-copula-based postprocessing of wind speed ensemble forecasts},
  author={Jobst, David and M{\"o}ller, Annette and Gro{\ss}, J{\"u}rgen},
  journal={Quarterly Journal of the Royal Meteorological Society},
  volume={149},
  number={755},
  doi={10.1002/qj.4521},
  pages={2575--2597},
  year={2023},
  publisher={Wiley Online Library}
}

@article{jobst2025,
  title={D-vine {G}eneralized {A}dditive {M}odel copula-based quantile regression with application to ensemble postprocessing},
  author={Jobst, David and M{\"o}ller, Annette and Gro{\ss}, J{\"u}rgen},
  journal={Journal of the Royal Statistical Society, Series C},
  year={2025},
  doi = {10.1093/jrsssc/qlaf011}
}

@article{Jobst2024,
  author       = {Jobst, David and M\"oller, Annette and Gro{\ss}, J\"urgen},
  year         = {2024},
  journal = {Quarterly Journal of the Royal Meteorological Society},
  title        = {Time-series-based ensemble model output statistics for temperature forecasts postprocessing},
  doi          = {10.1002/qj.4844},
  issn         = {1477-870X},
  number       = {765},
  pages        = {4838--4855},
  volume       = {150},
  publisher    = {Wiley},
}

@article{Jobst&2024b,
  title={Gradient-{B}oosted {G}eneralized {L}inear {M}odels for {C}onditional {V}ine {C}opulas},
  author={Jobst, David and M{\"o}ller, Annette and Gro{\ss}, J{\"u}rgen},
  journal={Environmetrics},
  doi={10.1002/env.2887},
  year={2024}
}

@article{kraus2017d,
  title={D-vine copula based quantile regression.},
  author={Kraus, Daniel and Czado, Claudia},
  journal={Computational Statistics \& Data Analysis},
  volume={110},
  pages={1--18},
  doi={10.1016/j.csda.2016.12.009},
  year={2017},
  publisher={Elsevier}
}

@Article{Leutbecher2008,
  author    = {Martin Leutbecher and Tim N. Palmer},
  journal   = {Journal of Computational Physics},
  title     = {Ensemble forecasting},
  year      = {2008},
  number    = {7},
  pages     = {3515--3539},
  volume    = {227},
  doi       = {10.1016/j.jcp.2007.02.014},
  publisher = {Elsevier {BV}},
}

@Article{Matheson1976,
  author    = {James E. Matheson and Robert L. Winkler},
  journal   = {Management Science},
  title     = {Scoring Rules for Continuous Probability Distributions},
  year      = {1976},
  number    = {10},
  pages     = {1087--1096},
  volume    = {22},
  doi       = {10.1287/mnsc.22.10.1087},
  publisher = {Institute for Operations Research and the Management Sciences ({INFORMS})},
}

@article{moller2018vine,
  title={Vine copula based post-processing of ensemble forecasts for temperature},
  author={M{\"o}ller, Annette and Spazzini, Ludovica and Kraus, Daniel and Nagler, Thomas and Czado, Claudia},
  journal={ar{X}iv preprint},
  year={2018},
  doi = {10.48550/arXiv.1811.02255}
}

@Article{Moeller2016,
  author    = {Annette M\"oller and J\"urgen Gro{\ss}},
  journal   = {Quarterly Journal of the Royal Meteorological Society},
  title     = {Probabilistic temperature forecasting based on an ensemble autoregressive modification},
  year      = {2016},
  number    = {696},
  pages     = {1385--1394},
  volume    = {142},
  doi       = {10.1002/qj.2741},
  publisher = {Wiley},
}

@Article{Moeller2019,
  author    = {Annette M\"oller and J\"urgen Gro{\ss}},
  journal   = {Quarterly Journal of the Royal Meteorological Society},
  title     = {Probabilistic temperature forecasting with a heteroscedastic autoregressive ensemble postprocessing model},
  year      = {2019},
  number    = {726},
  pages     = {211--224},
  volume    = {146},
  doi       = {10.1002/qj.3667},
  publisher = {Wiley},
}

@misc{Moeller2023,
  author = {M{\"o}ller, A.},
  title = {{EUPP}-benchmark/{ESSD-AR-EMOS}: version 1.0 release},
  note   = {\doi{10.5281/zenodo.7858171}},
  year={2023}
}

@Manual{kde1d,
  title = {kde1d: Univariate Kernel Density Estimation},
  author = {Thomas Nagler and Thibault Vatter},
  year = {2025},
  note = {R package version 1.1.1},
  url = {https://CRAN.R-project.org/package=kde1d},
  doi = {10.32614/CRAN.package.kde1d},
}

@Manual{vinereg,
  title = {vinereg: {D-Vine} Quantile Regression},
  author = {Thomas Nagler},
  year = {2024},
  note = {R package version 0.10.0},
  url = {https://tnagler.github.io/vinereg/},
  doi = {10.32614/CRAN.package.vinereg},
}

@article{raftery2005using,
  title={Using Bayesian model averaging to calibrate forecast ensembles},
  author={Raftery, Adrian E and Gneiting, Tilmann and Balabdaoui, Fadoua and Polakowski, Michael},
  journal={Monthly weather review},
  volume={133},
  number={5},
  pages={1155--1174},
  year={2005},
  publisher={American Meteorological Society},
  doi = {10.1175/MWR2906.1},
}

@article{Rasp2018,
  author    = {Stephan Rasp and Sebastian Lerch},
  journal   = {Monthly Weather Review},
  title     = {Neural Networks for Postprocessing Ensemble Weather Forecasts},
  year      = {2018},
  number    = {11},
  pages     = {3885--3900},
  volume    = {146},
  doi       = {10.1175/mwr-d-18-0187.1},
  publisher = {American Meteorological Society},
}

@inproceedings{sklar1959fonctions,
  title={Fonctions de r{\'e}partition {\`a} n dimensions et leurs marges},
  author={Sklar, Abe},
  booktitle={Annales de l'ISUP},
  volume={8},
  pages={229--231},
  year={1959}
}

@Article{Wilks2016,
  author    = {D. S. Wilks},
  journal   = {Bulletin of the American Meteorological Society},
  title     = {The Stippling Shows Statistically Significant Grid Points: How Research Results are Routinely Overstated and Overinterpreted, and What to Do about It},
  year      = {2016},
  number    = {12},
  pages     = {2263--2273},
  volume    = {97},
  doi       = {10.1175/bams-d-15-00267.1},
  publisher = {American Meteorological Society},
}

@Article{Guo2016,
  author    = {Guo, Cheng and Berkhahn, Felix},
  title     = {Entity Embeddings of Categorical Variables},
  doi       = {10.48550/arxiv.1604.06737},
  journal = {ar{X}iv preprint},
  year      = {2016},
}

@Article{Schulz2021a,
  author    = {Benedikt Schulz and Sebastian Lerch},
  journal   = {Monthly Weather Review},
  title     = {Machine learning methods for postprocessing ensemble forecasts of wind gusts: A systematic comparison},
  year      = {2022},
  volume = {150}, 
  number = {1}, 
  pages = {235--257},
  doi       = {10.1175/mwr-d-21-0150.1},
  publisher = {American Meteorological Society},
}

@Article{Kingma2014,
  author = {Kingma, Diederik P. and Ba, Jimmy},
  title  = {Adam: A Method for Stochastic Optimization},
  doi    = {10.48550/arxiv.1412.6980},
  journal = {ar{X}iv preprint},
  year   = {2014},
}

@Article{Murphy1973,
  author       = {Murphy, Allan H.},
  year         = {1973},
  journal = {Journal of Applied Meteorology},
  title        = {Hedging and Skill Scores for Probability Forecasts},
  doi          = {10.1175/1520-0450(1973)012<0215:hassfp>2.0.co;2},
  number       = {1},
  pages        = {215--223},
  volume       = {12},
  publisher    = {American Meteorological Society},
}

@article{Clayton1978,
  author  = {Clayton, Donald G.},
  title   = {A model for association in bivariate life tables and its
             application in epidemiological studies of familial tendency in chronic disease incidence.},
  journal = {Biometrika},
  volume  = {65},
  number  = {1},
  doi={10.1093/biomet/65.1.141},
  pages   = {141--151},
  year    = {1978},
}

@article{Jacobs1991,
  author    = {Jacobs, Robert A. and Jordan, Michael I. and
               Nowlan, Steven J. and Hinton, Geoffrey E.},
  title     = {Adaptive Mixtures of Local Experts},
  journal   = {Neural Computation},
  volume    = {3},
  number    = {1},
  pages     = {79--87},
  year      = {1991},
  doi       = {10.1162/neco.1991.3.1.79}
}

@article{Jordan1994,
  author    = {Jordan, Michael I. and Jacobs, Robert A.},
  title     = {Hierarchical Mixtures of Experts and the EM Algorithm},
  journal   = {Neural Computation},
  volume    = {6},
  number    = {2},
  pages     = {181--214},
  year      = {1994},
  doi       = {10.1162/neco.1994.6.2.181}
}

@article{Ba2016,
  title  = {Layer Normalization},
  author = {Ba, Jimmy Lei and Kiros, Jamie Ryan and Hinton, Geoffrey E.},
  journal = {arXiv preprint},
  year   = {2016},
  doi = {10.48550/arXiv.1607.06450},
}

@article{hendrycks2016gaussian,
  author       = {Hendrycks, Dan and Gimpel, Kevin},
  title        = {Gaussian Error Linear Units (GELUs)},
  journal = {arXiv preprint},
  year         = {2016},
  doi = {10.48550/arXiv.1606.08415},
}

@article{Srivastava2014,
  author  = {Srivastava, Nitish and Hinton, Geoffrey and
             Krizhevsky, Alex and Sutskever, Ilya and
             Salakhutdinov, Ruslan},
  title   = {Dropout: A Simple Way to Prevent Neural Networks from Overfitting},
  journal = {Journal of Machine Learning Research},
  volume  = {15},
  number  = {56},
  pages   = {1929--1958},
  year    = {2014},
  url = {https://www.jmlr.org/papers/v15/srivastava14a.html},
}

@article{Harvey1976,
  author  = {Harvey, Andrew C.},
  title   = {Estimating Regression Models with Multiplicative
             Heteroscedasticity},
  journal = {Econometrica},
  year    = {1976},
  volume  = {44},
  number  = {3},
  pages   = {461--465},
  doi = {10.2307/1913974},
}

@article{funk2026towards,
  title={Towards more realistic climate model outputs: a multivariate bias correction based on zero-inflated vine copulas},
  author={Funk, Henri and Ludwig, Ralf and K{\"u}chenhoff, Helmut and Nagler, Thomas},
  journal={Journal of the Royal Statistical Society Series C: Applied Statistics},
  volume={75},
  number={2},
  pages={271--302},
  year={2026},
  doi={10.1093/jrsssc/qlaf044},
  publisher={Oxford University Press, UK}
}

@article{buchner2026bivariate,
  title={Bivariate postprocessing of wind vectors},
  author={Buchner, Ferdinand and Jobst, David and M{\"o}ller, Annette and Czado, Claudia},
  journal={Quarterly Journal of the Royal Meteorological Society},
  pages={e70188},
  year={2026},
  volume={152},
  number={778},
  doi={10.1002/qj.70188},
  publisher={Wiley Online Library}
}

\end{document}